\documentclass[superscriptaddress,aps,preprintnumbers,amsmath,showpacs,amssymb,prd,nofootinbib,reprint,onecolumn,floatfix]{revtex4-2}

\usepackage{graphicx}
\usepackage[colorlinks,allcolors=blue]{hyperref} 
\usepackage{amsmath,amssymb,bm}
\usepackage[T1]{fontenc}
\usepackage{mathtools}

\begin{document}

\preprint{TU-1339, RIKEN-iTHEMS-Report-26}

\title{Axion strings and domain walls with global and local symmetries}

\author{Kai Murai}
\email{kai.murai.e2@tohoku.ac.jp}
\affiliation{Department of Physics, Tohoku University, Sendai, Miyagi 980-8578, Japan} 
\affiliation{RIKEN Center for Interdisciplinary Theoretical and Mathematical Sciences (iTHEMS), RIKEN, Wako 351-0198, Japan}
\author{Fuminobu Takahashi}
\email{fumi@tohoku.ac.jp}
\affiliation{Department of Physics, Tohoku University, Sendai, Miyagi 980-8578, Japan} 
\affiliation{Kavli IPMU (WPI), UTIAS, University of Tokyo, Kashiwa 277-8583, Japan}

\begin{abstract}
    We study the formation and evolution of axion strings and domain walls in multi-axion systems with both global and local symmetries. Analogous to string bundles in purely global systems, composite strings can form through inter-string forces and the tension of domain walls connecting individual strings. As a concrete example, we consider a system of two complex scalar fields charged under a local $U(1)$ symmetry, in which one phase combination is eaten by the gauge field while the orthogonal combination remains as a physical axion. We show that, as in the purely global case, string bundles can form when one of the fundamental string species has a domain-wall number of unity. In the presence of the gauge symmetry, however, these bundles correspond to pure local strings with no net axion winding and hence no domain walls extending outward. This provides a mechanism for avoiding the axion domain-wall problem without additional explicit Peccei--Quinn symmetry breaking. It can be viewed as a gauged version of the previously proposed solution involving an additional massless (or extremely light) axion, with the symmetry associated with the massless axion mode promoted to a local symmetry. We also extend our discussion to systems with more than two complex scalar fields. Finally, we construct a QCD axion realization of this mechanism and discuss its cosmological implications, including the production of axion dark matter and gravitational waves.
    \end{abstract}

\maketitle

\section{Introduction}

The Peccei--Quinn (PQ) mechanism~\cite{Peccei:1977hh,Peccei:1977ur} provides a solution to the strong CP problem by promoting the QCD theta angle to a dynamical field, the axion~\cite{Weinberg:1977ma,Wilczek:1977pj}.
The axion has also attracted considerable attention as a promising dark matter candidate (see, e.g., Refs.~\cite{Kim:2008hd,Arias:2012az,Marsh:2015xka,DiLuzio:2020wdo,OHare:2024nmr,Arza:2026rsl} for reviews), and its production mechanism and cosmological evolution depend on whether the PQ symmetry is spontaneously broken before or after inflation.
If the PQ symmetry is broken well before the end of inflation and is not subsequently restored, axion topological defects are exponentially diluted by inflation, and the axion field becomes almost homogeneous throughout the observable universe.
In this case, the axion abundance is determined by the initial misalignment angle of the axion field~\cite{Preskill:1982cy,Abbott:1982af,Dine:1982ah}.
On the other hand, if the PQ symmetry is broken after inflation, the axion field takes random values in different Hubble patches, and cosmic strings are formed at the PQ phase transition.
When the axion potential arises through non-perturbative QCD effects, domain walls are formed and attached to the cosmic strings.

In the conventional scenario with a single PQ scalar field, the fate of the string-wall network is determined by the number of domain walls attached to each cosmic string, i.e., the domain-wall number $N_\mathrm{DW}$.%
\footnote{%
    Note that some studies define it as the number of physically distinct vacua, a definition that generally differs from the one adopted here.
}
When $N_\mathrm{DW} = 1$, i.e., when a single domain wall is attached to each axion string, the wall tension drives the collapse of the network.
In this process, the energy stored in the string-wall network is converted mainly into axions, which can account for dark matter~\cite{Davis:1986xc}.
On the other hand, when $N_\mathrm{DW} > 1$, multiple walls are attached to each string, and the forces exerted by their tensions can balance one another.
As a result, the string-wall network becomes long-lived, and domain walls can eventually dominate the energy density of the universe, leading to the cosmological domain-wall problem~\cite{Zeldovich:1974uw}.
Therefore, in conventional single-field axion models, the post-inflationary axion scenario requires either $N_\mathrm{DW} = 1$ or an additional mechanism that eliminates domain walls from the universe.

One way to avoid the domain-wall problem is to introduce a potential bias~\cite{Sikivie:1982qv,Hiramatsu:2012sc}.
A small additional potential term that explicitly breaks the PQ symmetry can lift the degeneracy among the vacua and create a pressure difference across the domain walls.
As a result, the string-wall network collapses, leaving the axion field in the global minimum of the total axion potential.
However, such explicit breaking generally shifts the potential minimum away from the CP-conserving point and could spoil the axion solution to the strong CP problem~\cite{Hiramatsu:2012sc,Caputo:2019wsd,Beyer:2022ywc}.
This difficulty can be avoided if the additional PQ symmetry breaking is significant only in the early universe and becomes negligible at late times.
Such time-dependent PQ symmetry breaking can arise through mechanisms such as the Witten effect~\cite{Kawasaki:2015lpf,Nomura:2015xil,Kawasaki:2017xwt,Sato:2018nqy}, new confining gauge interactions~\cite{Barr:2014vva,Takahashi:2015waa,Reig:2019vqh}, and a non-minimal coupling to gravity~\cite{Takahashi:2015waa}.

Another alternative approach to the domain-wall problem, which does not rely on additional explicit PQ breaking, is to extend axion models with multiple axions, where the structure and dynamics of topological defects can be qualitatively different from those in the conventional single-field scenario.
An interesting feature of multi-axion systems is the existence of composite strings, in which individual strings are bound together by inter-string forces and/or domain walls.
In aligned and clockwork axion models, strings associated with different PQ fields can be connected by domain walls and can form composite strings with no domain walls extending outward~\cite{Higaki:2016jjh,Long:2018nsl}. 
Such composite strings are called string bundles.
More general string-wall configurations and their dynamics have also been investigated in two-field setups~\cite{Benabou:2023npn,Eto:2023aqr,Lee:2024xjb,Lee:2024toz,Lee:2025zpn,Kondo:2025hdc}.
In particular, in our recent work~\cite{Lee:2025zpn}, we proposed a solution to the QCD axion domain-wall problem by introducing an additional massless (or extremely light) axion coupled to gluons.
In this scenario, the QCD axion domain walls can be confined within composite string configurations, forming cosmologically harmless string bundles.
The resulting bundles carry winding of an additional massless axion that is not lifted by the QCD potential. 
A related two-axion scenario in which a second potential later causes the string-bundle network to collapse was studied in Ref.~\cite{Lee:2026umy}.
Thus, the existence of such an almost massless axion as well as string bundles plays a crucial role in resolving the domain-wall problem in this model.

The success of this mechanism relies on the high quality of the global $U(1)$ symmetry associated with the additional massless axion~\cite{Lee:2025zpn}.
We now ask whether a similar mechanism can operate if the shift symmetry along the massless axion is gauged.
To address this question, we consider a two-field extension of the Abelian Higgs model in which both complex scalars are charged under a local $U(1)$ symmetry and acquire vacuum expectation values (VEVs) at low energies.
One linear combination of their phases is absorbed by the gauge field through the Higgs mechanism, while the orthogonal gauge-invariant combination remains as a physical axion field.
In the absence of the axion potential, this direction corresponds to a Nambu--Goldstone boson associated with a remaining global $U(1)$ symmetry.
Therefore, this model admits both pure local strings and strings carrying
nonzero physical axion winding.
Around a pure local string, the physical axion field does not wind, and the configuration behaves like an ordinary local string in the Abelian Higgs model, i.e., the Abrikosov--Nielsen--Olesen vortex~\cite{Nielsen:1973cs}.

In the two-field setup, string configurations are characterized by the two winding numbers.
Certain combinations of these winding numbers correspond to pure local strings, around which the physical axion does not wind.
When the axion potential becomes relevant, domain walls form and attach to strings with nonzero axion winding.
While domain walls attached to strings with nonzero net axion winding extend outward, they can be confined within composite pure local strings.
Thus, if pure local strings are efficiently formed, domain walls can be effectively eliminated from the universe.
The efficiency of this mechanism depends on the charge assignments of the two scalar fields, and the domain-wall problem can be avoided for appropriate choices.

During the formation of pure local strings, physical axions are emitted from the collapsing domain walls.
The subsequent evolution of pure local strings can generate a stochastic gravitational-wave background.
The string bundles in our previous global model can likewise produce an appreciable gravitational-wave signal at sufficiently large VEVs~\cite{Lee:2025zpn}.
In the present model, however, the pure local strings have no long-range axion gradient and radiate a larger fraction of their energy into gravitational waves, allowing a comparable signal at a lower string tension.

Finally, we construct a phenomenologically viable QCD axion model that realizes the gauged version of the string-bundle mechanism. 
By adopting a variant axion model, we obtain the desired QCD anomaly coefficient, for which pure local strings can form efficiently.
We also evaluate the resulting axion abundance and gravitational-wave signal. 
We find that QCD axions emitted by the collapsing domain walls can account for all of the dark matter and that the resulting network of pure local strings can generate a gravitational-wave signal within reach of future experiments.

Before closing this section, let us mention the related works in the past.
It was pointed out long ago in Ref.~\cite{Barr:1982uj} that discrete vacuum degeneracy is absent in theories with multiple global $U(1)$ symmetries if the greatest common divisor of the anomaly coefficients is unity.
Their argument was based on the vacuum structure, without addressing the dynamics of the string-wall network. 
It was subsequently pointed out in Ref.~\cite{Barr:1986hs} that the domain-wall problem may persist even in the absence of discrete vacuum degeneracy.
They argued that the problem could be avoided if there were sufficiently abundant strings attached to a single domain wall, which could perforate and fragment the domain walls.
They did not, however, consider the dynamical formation of string bundles, which can play a crucial role in the evolution of the string-wall network, as discussed in Refs.~\cite{Higaki:2016jjh,Lee:2024toz,Lee:2025zpn}.

A related but distinct approach is the Lazarides--Shafi mechanism~\cite{Lazarides:1982tw}, in which apparently distinct axion vacua are identified by embedding the residual discrete PQ symmetry into the center of a gauge group.
An extension involving a global non-Abelian family symmetry was considered in Ref.~\cite{Barr:1982bb}, where the axion vacua are continuously connected along the associated flat directions.
The vacuum identification does not necessarily require an embedding into the center, as demonstrated in Ref.~\cite{Sato:2018nqy}, where Alice strings carrying fractional PQ winding are attached to a single domain wall each (see also Ref.~\cite{Chatterjee:2019rch}).
In these constructions, the existence and nature of fundamental strings depend on the symmetry-breaking pattern and the topology of the vacuum manifold.
In particular, the continuous symmetry connecting apparently distinct axion vacua does not necessarily give rise to an independent species of topologically stable strings.
By contrast, in the two-field models considered here, there are two distinct species of fundamental strings associated with the independent phase windings of the two PQ scalars.
It is precisely the existence of these two string species that allows domain walls to disappear through the formation of string bundles with vanishing net axion winding.

The absence of discrete vacuum degeneracy does not by itself guarantee the rapid disappearance of a string-wall network~\cite{Higaki:2016jjh,Lu:2023ayc}.
This issue was also discussed in the context of gauged PQ models~\cite{Fukuda:2017ylt,Fukuda:2018oco,Ibe:2018hir}, in which an anomaly-free linear combination of two PQ symmetries is gauged.
In particular, Ref.~\cite{Fukuda:2018oco} pointed out the possibility of forming pure local strings by combining fundamental strings associated with different PQ fields.
However, it was argued that such composite strings would be unlikely to form efficiently, especially for hierarchical symmetry-breaking scales, and hence that the domain-wall problem would persist even in the absence of discrete vacuum degeneracy.

The formation and evolution of cosmic strings in theories with both global and local $U(1)$ symmetries were subsequently studied in Refs.~\cite{Hiramatsu:2019tua,Hiramatsu:2020zlp}.
Their lattice simulations showed that various types of strings, including pure local strings, are generated after spontaneous symmetry breaking and that long-range interactions can lead to the formation of composite strings.
For suitable VEV hierarchies and charge assignments, the fraction of strings with multiple windings of the physical axion decreases as the network evolves.
However, pure local strings remained subdominant in their three-dimensional benchmark simulations, and a nonvanishing fraction of strings with multiple axion windings persisted.
Importantly, their simulations did not include the axion potential, and hence the effects of domain walls on string composition and the subsequent network evolution were not investigated.
In the present work, we emphasize that the domain walls themselves can drive the formation of pure local strings, even if their formation through inter-string forces alone is inefficient.
This mechanism is closely related to the formation of string bundles in purely global multi-axion models~\cite{Higaki:2016jjh,Lee:2024toz,Lee:2025zpn}.

The cosmological implications of strings in a similar two-field model were studied in Ref.~\cite{Niu:2023khv}.
The authors focused on the case where the two scalar fields have equal gauge charges and hierarchical VEVs.
In this case, both types of elementary strings carry unit axion winding in magnitude, while their tensions can differ significantly due to the hierarchy of the VEVs.
They pointed out that the large tension of the heavier strings can delay the collapse of the string-wall network and that axion emission from these strings can enhance the axion dark matter abundance.
They also discussed the formation of pure local strings as bound states of the two types of elementary strings.
In the present work, we are particularly interested in the case where one type of elementary string carries multiple units of axion winding and is therefore attached to multiple domain walls.

More recently, Ref.~\cite{Mupo:2025ner} studied topological defects in the Barr--Seckel model.
They showed that, for a unique physical axion vacuum, the winding numbers of any string can be algebraically decomposed into those of pure local strings and unit-winding axion strings.
They claimed that domain walls could induce the corresponding string decomposition once the energy stored in the walls becomes sufficiently large.
This possibility has also been considered in subsequent studies of high-quality axion models~\cite{Babu:2026rbh,Davighi:2026khn}.
However, the decomposition of elementary strings requires the formation of additional string cores, and the availability of sufficient energy does not guarantee that this process occurs dynamically.
Quantum nucleation of such string cores is expected to be exponentially suppressed.
As we will discuss later, such a decomposition is unlikely to occur efficiently.
In contrast, the mechanism studied in the present work relies on the composition of pre-existing strings rather than their decomposition.

A broader class of related constructions has recently been proposed as `big axions'~\cite{Banks:2026yhy}, in which the physical axion emerges as a gauge-invariant combination of the phases of multiple complex scalar fields charged under multiple local $U(1)$ symmetries.
This framework generalizes the Barr--Seckel construction and allows for high-quality axions through appropriate charge matrices.
While the authors discuss the possible formation of strings attached to a single domain wall, the subsequent evolution of the string-wall network is not investigated in detail.

The rest of this paper is organized as follows.
In Sec.~\ref{sec: overview}, we briefly overview our setup and highlight its similarities to and differences from global multi-axion models.
In Sec.~\ref{sec: model}, we introduce the model setup and discuss the properties and dynamics of cosmic strings and domain walls, including the disappearance of domain walls through the formation of pure local strings.
In Sec.~\ref{sec: lattice}, we investigate the formation of pure local strings using numerical lattice simulations.
We present an application of this mechanism to the QCD axion and discuss the production of axion dark matter and gravitational waves in Sec.~\ref{sec: QCD axion application}.
Sec.~\ref{sec: conclusion} summarizes our results.

\section{From global string bundles to pure local strings}
\label{sec: overview}

In this section, we clarify the relation between global string bundles~\cite{Higaki:2016jjh,Lee:2024toz,Lee:2025zpn} and pure local strings. 
We start with a two-axion model with two global $U(1)$ symmetries and then gauge the $U(1)$ symmetry preserved by the axion potential. 
While the winding-number condition for confining domain walls remains unchanged, gauging this symmetry turns global string bundles into pure local strings.

Let us first consider two complex scalar fields, $\Phi_1$ and $\Phi_2$, whose independent phase rotations define a global $U(1)_1\times U(1)_2$ symmetry.
Both fields acquire nonzero VEVs, and we denote their phases by $\theta_1$ and $\theta_2$, respectively.
We introduce a potential that explicitly breaks the $U(1)_1\times U(1)_2$ symmetry to a single $U(1)$ symmetry and depends only on the combination
\begin{align}
    \Theta = a\theta_1+b\theta_2
    \ ,
    \label{eq: Theta}
\end{align}
where $a$ and $b$ are coprime positive integers~\cite{Barr:1982uj}.
This potential gives a mass to the axion associated with $\Theta$, while the orthogonal mode remains massless.
When the potential becomes relevant, domain walls form and attach to strings carrying nonzero winding of $\Theta$.
The tension of these walls can pull strings together to form composite configurations called string bundles~\cite{Higaki:2016jjh,Lee:2024toz,Lee:2025zpn}, around which the net winding of $\Theta$ vanishes.
Consequently, domain walls become confined within string bundles.
These bundles carry nonzero winding associated with the remaining global $U(1)$ symmetry and therefore behave as global strings with long-range gradients of the massless axion.
If the remaining $U(1)$ symmetry is explicitly broken by an additional potential term, new domain walls can form and attach to the string bundles.

Next, we gauge the $U(1)$ symmetry preserved by the axion potential by assigning the gauge charges $q_1=b$ and $q_2=-a$ to $\Phi_1$ and $\Phi_2$, respectively.
With this choice, $\Theta$ defined in Eq.~\eqref{eq: Theta} is gauge invariant, and hence a potential depending on $\Theta$ is allowed.
The angular mode along the gauge direction is absorbed by the gauge field, leaving only the orthogonal mode as the physical axion.
Gauge invariance requires any axion potential to depend only on $\Theta$.
As in the global scenario, strings can combine into configurations with no net winding of $\Theta$.
Here, however, the remaining winding lies entirely in the gauge direction, and we refer to such configurations as pure local strings.
Around pure local strings, the gauge field compensates for the scalar phase gradients far from the string cores, with magnetic flux localized in the vicinity of the cores.
Unlike global string bundles, pure local strings carry no net winding of any physical angular field.
Therefore, no additional gauge-invariant potential can induce domain walls extending outward from them.

\begin{figure}[t]
    \centering
    \includegraphics[width=0.75\linewidth]{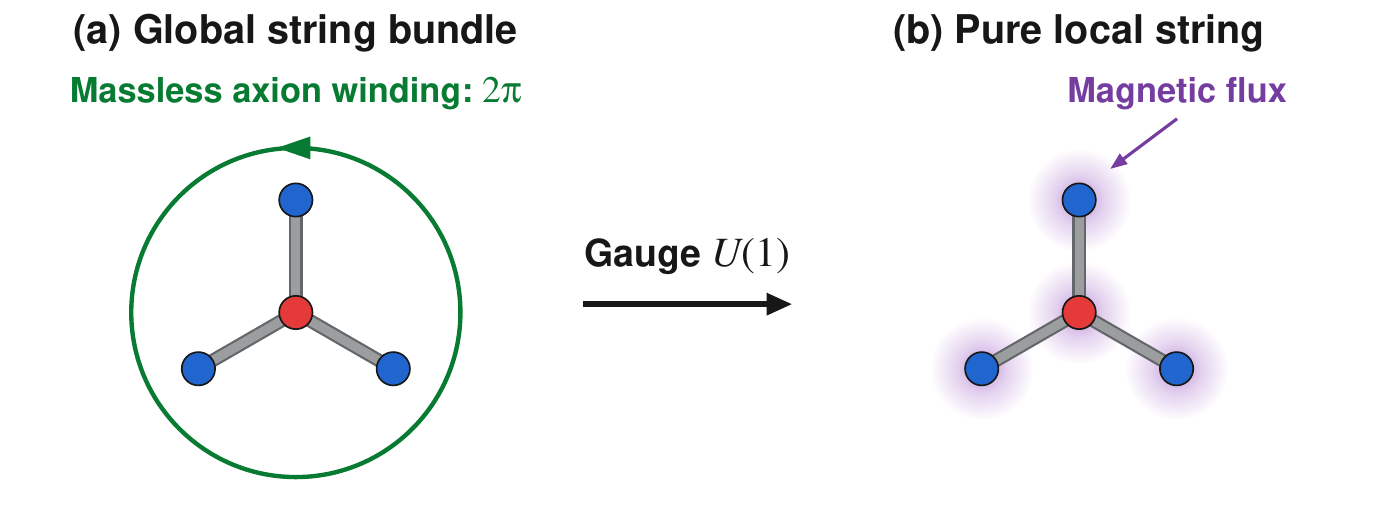}
    \caption{
    Schematic cross sections of a global string bundle (a) and its gauged counterpart (b) for $(a,b)=(3,1)$ and an axion potential proportional to $1-\cos\Theta$.
    The red dot represents a $\Phi_1$ string with winding numbers $(w_1,w_2)=(1,0)$, the blue dots represent $\Phi_2$ anti-strings with $(w_1,w_2)=(0,-1)$, and the gray lines represent domain walls.
    In both cases, the total winding numbers are $(1,-3)$, so that the net winding of $\Theta=3\theta_1+\theta_2$ vanishes.
    The global string bundle carries a unit winding of the massless axion (green arrow).
    Gauging the remaining $U(1)$ symmetry with charges $(q_1,q_2)=(1,-3)$ turns the string bundle into a pure local string carrying magnetic flux localized near the string cores (purple shading).
    }
    \label{fig:global_local_bundle}
\end{figure}

Thus, the same cancellation of the net winding of $\Theta$ leads to global string bundles in the global scenario and pure local strings in the gauged scenario. Figure~\ref{fig:global_local_bundle} illustrates the correspondence between a global string bundle and its gauged counterpart for $(a,b)=(3,1)$.
However, if these composite strings require a complicated arrangement of elementary strings, their formation can be highly inefficient in the early universe, leaving a long-lived domain-wall network~\cite{Higaki:2016jjh,Lee:2024toz}.
A similar issue arises for strings attached to a single domain wall: the existence of such string configurations does not guarantee the disappearance of the domain-wall network unless they are actually formed and serve as boundaries of the network~\cite{Lee:2024toz,Lu:2023ayc}.
In the following sections, we discuss the properties and dynamics of topological defects in the gauged scenario in more detail.

\section{A two-field model with a local \texorpdfstring{$U(1)$}{U(1)} symmetry}
\label{sec: model}

In this section, we study the properties and formation of composite strings in more detail in a two-field model with a local $U(1)$ symmetry.
We consider two complex scalar fields, $\Phi_1$ and $\Phi_2$, charged under a local $U(1)$ symmetry with gauge field $A_\mu$.
We take their charges $q_1$ and $q_2$ to be coprime integers.
Under a local gauge transformation parameterized by $\lambda$, the scalar fields transform as
\begin{align}
    \Phi_i
    \to
    \Phi_i e^{i q_i \lambda}
    .
    \label{eq: gauge transf}
\end{align}
In addition to the local $U(1)$ symmetry, we assume an independent global $U(1)$ symmetry, which is explicitly broken only by the gauge-invariant axion potential.

We assume that both $\Phi_1$ and $\Phi_2$ acquire nonzero VEVs, $\langle \Phi_i \rangle = f_i/\sqrt{2}$, at low energies.
Then, we can represent the excitations around the VEVs as
\begin{align}
    \Phi_i
    =
    \frac{f_i+\rho_i}{\sqrt{2}} e^{i a_i/f_i}
    \qquad
    (i=1,2)
    ,
\end{align}
where $\rho_i$ and $a_i$ are the radial and angular components, respectively.
For later convenience, we define the dimensionless phase components, $\theta_i \equiv a_i/f_i$.
These nonzero VEVs of $\Phi_i$ spontaneously break both the local and global $U(1)$ symmetries.
The gauge-invariant combination of the phases corresponds to a physical Nambu--Goldstone mode associated with the global $U(1)$ symmetry.
Such a linear combination can be written as
\begin{align}
    \Theta
    =
    \sum_i n_i \theta_i
    ,
\end{align}
where the coefficient vector $n$ satisfies
\begin{align}
    \sum_i n_i q_i
    =
    0
    \ .
\end{align}
In the following, we refer to $\Theta$ as an axion and choose
\begin{align}
    (n_1,n_2)
    =
    (-q_2,q_1)
    \ .
\end{align}
The angular mode orthogonal to the axion in the canonically normalized field space spanned by $a_i$ corresponds to the gauge direction.
We define the corresponding dimensionless field as
\begin{align}
    \vartheta
    \equiv
    \frac{\sum_i q_i f_i^2 \theta_i}
    {\sum_i q_i^2 f_i^2}
    \ .
\end{align}
Here, we choose the normalization of $\vartheta$ such that it transforms as $\vartheta\to\vartheta+\lambda$ under the gauge transformation~\eqref{eq: gauge transf}.
While the gradients of $\Theta$ cannot be compensated by the gauge field, those of $\vartheta$ can, and the latter mode is absorbed by the gauge field through the Higgs mechanism.

This setup was considered in the context of the axion quality problem~\cite{Barr:1992qq}.%
\footnote{%
    A similar setup has also been employed in lattice simulations to realize global strings with a large tension~\cite{Klaer:2017qhr,Klaer:2017ond}.
}
Thanks to the gauge symmetry, the potential for $\Theta$ can arise only from gauge-invariant operators, such as $\Phi_1^{q_2} \Phi_2^{\dag q_1}$ for positive $q_1$ and $q_2$.
For sufficiently large $|q_1|+|q_2|$, such operators have a large mass dimension, and the axion potential induced by quantum-gravity effects is strongly suppressed by powers of the Planck scale, thereby preserving the Peccei--Quinn solution to the strong CP problem.
This is known as the Barr--Seckel model~\cite{Barr:1992qq}.
In our analysis of the domain-wall problem, we assume that the scalar sector respects a global $U(1)_{\rm PQ}$ symmetry in addition to the gauge symmetry, so we need not restrict ourselves to large values of $|q_1|+|q_2|$.
As we will see, relatively small values of this sum are in fact favored.

\subsection{Cosmic strings}

Next, we discuss cosmic strings in this model.
If both scalar fields acquire nonzero VEVs after inflation, both $\Phi_1$ strings and $\Phi_2$ strings form.
If instead both fields acquire their VEVs well before the end of inflation and the symmetry is not subsequently restored, inflation dilutes any strings that have formed, leaving them effectively absent from the observable universe.%
\footnote{%
    A mixed pre- and post-inflationary scenario is also possible in models with multiple PQ scalar fields~\cite{Lee:2024toz}.
}
In this work, we focus on the case in which both fields acquire their VEVs after inflation.

In general, we can consider various string configurations, including unit-winding strings associated with either $\Phi_1$ or $\Phi_2$, as well as composite strings with arbitrary windings in both fields.
To characterize such string configurations, we introduce a winding vector,
\begin{align}
    \vec{w}
    =
    \begin{pmatrix}
        w_1 \\ w_2
    \end{pmatrix}
    \in \mathbb{Z}^2
    \ ,
\end{align}
where $w_i$ denotes the winding number of $\Phi_i$, namely, its phase changes by $2\pi w_i$ along a closed path that encircles the string once. 
Around a fundamental string of $\Phi_i$, only $\theta_i$ rotates by $\pm 2\pi$, and thus the winding vector is given by $w_j =\pm \delta_{ij}$.
Note that the overall sign of the winding number can be flipped by changing the direction of the closed path to measure the rotation of $\theta_i$.

Cosmic strings in this system can be classified in terms of their global and local windings.
We define the global and local windings as
\begin{equation}
\begin{aligned}
    k_\mathrm{gl}
    &\equiv
    \frac{\Delta\Theta}{2\pi}
    =
    \sum_i n_i w_i
    \ ,
    \\
    k_\mathrm{lc}
    &\equiv
    \frac{\Delta\vartheta}{2\pi}
    =
    \frac{\sum_i q_i f_i^2 w_i}
    {\sum_i q_i^2 f_i^2}
    \ ,
\end{aligned}
\end{equation}
where $\Delta$ denotes the change along a closed path encircling the string(s) once.
While $k_\mathrm{gl}$ is always an integer, $k_\mathrm{lc}$ depends on the scalar VEVs and is not necessarily an integer.
Accordingly, a general winding vector can be decomposed into global and local components as
\begin{align}
    \vec{w}
    =
    \vec{w}_\mathrm{gl}+\vec{w}_\mathrm{lc}
    \ ,
\end{align}
with
\begin{equation}
\begin{aligned}
    \vec{w}_\mathrm{gl}
    &=
    \frac{k_\mathrm{gl}}{\sum_i n_i^2/f_i^2}
    \begin{pmatrix}
        n_1/f_1^2 \\ n_2/f_2^2
    \end{pmatrix}
    \ ,
    \\
    \vec{w}_\mathrm{lc}
    &=
    k_\mathrm{lc}
    \begin{pmatrix}
        q_1 \\ q_2
    \end{pmatrix}=  k_\mathrm{lc} \vec{q}
    \ .
    \label{eq: global and local windings}
\end{aligned}
\end{equation}
This decomposition corresponds to the orthogonal projection of the winding vector onto the gauge and global directions in the $(\theta_1,\theta_2)$ field space with the metric, ${\rm diag}(f_1^2,f_2^2)$, induced by the kinetic terms.
Note that $\vec{w}_\mathrm{gl}$ and $\vec{w}_\mathrm{lc}$ are not necessarily integer vectors even though $\vec{w}$ is an integer vector. 
Thus, this decomposition is only formal and does not imply that a given cosmic string can be separated into string configurations with winding vectors of $\vec{w}_\mathrm{gl}$ and $\vec{w}_\mathrm{lc}$.

For a pure local string, only $\vartheta$ winds, i.e., $k_\mathrm{gl}=0$.
Since $q_1$ and $q_2$ are coprime integers, its winding vector is given by an integer multiple of the gauge-charge vector $q$.
In contrast, for a pure global string, only $\Theta$ winds, i.e., $k_\mathrm{lc}=0$.
From Eq.~\eqref{eq: global and local windings}, the winding numbers of a pure global string must satisfy
\begin{align}
    \frac{w_1}{w_2}
    =
    \frac{n_1 f_2^2}{n_2 f_1^2}
    \ .
\end{align}
Since $w_1$ and $w_2$ are integers, pure global string configurations do not exist for generic values of the decay constants.
This illustrates how the nature of axion strings can depend on the UV completion of the axion model.

When we consider the dynamics of the string-wall network, it is useful to focus on the winding of $\Theta$ to characterize strings.
As we will see below, this winding plays a central role in determining the number of domain walls induced by the axion potential.
We introduce an integer winding vector corresponding to a unit winding of $\Theta$:
\begin{align}
    \vec{w}_\Theta
    =
    \begin{pmatrix}
        l \\ m
    \end{pmatrix}
    \ , \quad 
    \sum_i n_i w_{\Theta,i}
    =
    - l q_2 + m q_1 = 1
    \ ,
    \label{eq:omegaTheta}
\end{align}
whose existence is guaranteed by B\'ezout's lemma.
Note that the choice of $w_\Theta$ is not unique because different choices are connected by the addition or subtraction of the pure local winding $(q_1,q_2)^{\mathrm{T}}$.
In general, $w_\Theta$ does not represent a pure global string, i.e., $\sum_i q_i f_i^2 w_{\mathrm{\Theta},i} \neq 0$.
Using $w_\Theta$, we can decompose an arbitrary winding vector into a sum of integer multiples of $w_\Theta$ and pure local winding.
In particular, the two fundamental winding vectors can be written as
\begin{equation}
\begin{aligned}
    \begin{pmatrix}
        1 \\ 0
    \end{pmatrix}
    &=
    -q_2
    \begin{pmatrix}
        l \\ m
    \end{pmatrix}
    +
    m 
    \begin{pmatrix}
        q_1 \\ q_2
    \end{pmatrix}
    =
    -q_2 \vec{w}_\Theta + m \vec{q}
    \ ,
\\
    \begin{pmatrix}
        0 \\ 1
    \end{pmatrix}
    &=
     q_1
    \begin{pmatrix}
        l \\ m
    \end{pmatrix}
    -
    l
    \begin{pmatrix}
        q_1 \\ q_2
    \end{pmatrix}
    =
    q_1 \vec{w}_\Theta - l \vec{q}
    \ .
    \label{eq: unit w decomposition}
\end{aligned}
\end{equation}

Upon spontaneous symmetry breaking, fundamental strings associated with the individual scalar fields are expected to form.
If the two scalars acquire their VEVs at different epochs, the gauge flux carried by strings formed at the earlier transition affects string formation at the later transition, inducing nontrivial windings of the second scalar around the pre-existing strings.
In addition, strings with nonzero global windings carry long-range gradient energy and interact with one another, allowing them to combine and form pure local strings.
These processes were studied numerically in Refs.~\cite{Hiramatsu:2019tua,Hiramatsu:2020zlp}.
Their lattice simulations showed that both pure local strings and strings with nonzero global winding are formed during symmetry breaking.
They also demonstrated that, for suitable charge assignments and hierarchies of the VEVs, interactions among strings promote the formation of pure local strings, while strings with unit axion winding remain the dominant population in the network.

\subsection{Domain walls}

Next, we discuss domain walls.
While the local symmetry must remain exact, the global $U(1)$ symmetry can be explicitly broken.
We introduce a single source for explicit breaking and assume the axion potential of 
\begin{align}
    V(\Theta)
    =
    \Lambda^4 \left[ 
        1 - \cos (n_\Theta \Theta)
    \right]
    \ ,
\end{align}
where $\Lambda$ parameterizes the height of the potential, and $n_\Theta$ is a positive integer.
Once this potential becomes relevant and the axion settles toward one of its minima, domain walls are formed around strings with nonzero windings of $\Theta$.
The number of domain walls $\mathcal{N}$ attached to each string with a winding vector $\vec{w}$ is given by
\begin{align}
    \mathcal{N}(w)
    \equiv 
    n_\Theta \Big|\sum_i n_i w_i \Big|
    =
    n_\Theta |-q_2 w_1 + q_1 w_2|
    \ .
    \label{eq: DW number two field}
\end{align}
In particular, pure local strings, $\vec{w} \propto \vec{q}$, carry no axion winding and therefore have no attached domain walls, $\mathcal{N}(w) = 0$.

Equation~\eqref{eq: unit w decomposition} gives a formal decomposition of an arbitrary cosmic string into integer multiples of $\vec{w}_\Theta$ and the pure local winding. 
If one considers that there is a string carrying a unit winding of $\Theta$, such a string would be attached to $n_\Theta$ domain walls.
An analogous decomposition can also be defined in theories without a local symmetry once the explicit breaking potential specifies a particular combination of phases. 
For example, a similar decomposition applies to a two-axion system with a single periodic potential.
Note that these formal decompositions do not necessarily occur dynamically as discussed below.

\subsection{Formation of strings with a single domain wall}

As seen in Eq.~\eqref{eq: DW number two field}, the number of domain
walls attached to a string is always a multiple of $n_\Theta$.
Thus, the resulting string-wall network is expected to be long-lived
for $n_\Theta > 1$.
On the other hand, when $n_\Theta = 1$, a winding vector corresponding
to a string attached to a single domain wall can always be constructed,
as shown in Eq.~\eqref{eq:omegaTheta}.
The existence of such a winding vector, however, does not imply that
the corresponding string configuration is actually formed in the
early universe.

If the decomposition of winding vectors in
Eq.~\eqref{eq: unit w decomposition} were dynamically realized
as the splitting of physical cosmic strings, all the resulting strings
would be attached to either zero or one domain wall.
The string-wall network would then decay, leaving no extended
domain walls.
However, whether such a splitting can actually occur is a highly
nontrivial dynamical question.

Ref.~\cite{Mupo:2025ner} proposed the dynamical realization of this
decomposition as a solution to the cosmological domain-wall problem.
They claimed that domain walls induce the splitting of cosmic strings
once the energy stored in the walls exceeds the additional energy
required to produce the daughter strings.
However, this macroscopic energy comparison does not establish that
the splitting can actually occur.

In particular, the decomposition of a fundamental string generally
requires the creation of additional string--anti-string pairs
associated with the underlying complex scalar fields.
This involves the excitation of the heavy radial modes and the
formation of new string cores.
Given the large hierarchy between the axion mass and the radial-mode
masses, it is difficult for the domain-wall tension to induce such
a process classically.
If the process instead proceeds through quantum nucleation,
it is expected to be exponentially suppressed.
Thus, the dynamical realization of the proposed decomposition
remains to be demonstrated.

The distinction between the absence of discrete vacuum degeneracy
and the actual disappearance of the domain-wall network
has been recognized in previous studies of multi-axion
models~\cite{Barr:1986hs,Higaki:2016jjh,Lu:2023ayc,Lee:2024toz}.
In particular, the formal existence of a string configuration
attached to a single domain wall is not sufficient to guarantee
the absence of the cosmological domain-wall problem.

In contrast to the decomposition mechanism discussed above,
the mechanism described in the next subsection relies on
the binding of pre-existing strings through domain-wall tension,
without requiring the creation of additional string cores.

\subsection{Formation of pure local strings}

An alternative possible mechanism of eliminating domain walls is the formation of composite strings with no domain walls extending outward.
In the present setup, such configurations correspond to pure local strings.
The minimal construction of a pure local string is characterized by the winding vector $\vec{w} = \vec{q}$, which can be understood as a superposition of $|q_1|$ unit strings of $\Phi_1$ and $|q_2|$ unit strings of $\Phi_2$, with the signs of their windings determined by the signs of $q_1$ and $q_2$.
For this configuration, the physical axion field $\Theta$ has no net winding, and therefore no domain wall extends outward from the composite string even after the axion potential becomes relevant.

The possibility of forming pure local strings by combining fundamental strings was previously discussed in the context of gauged PQ models~\cite{Fukuda:2018oco,Ibe:2018hir}.
However, it was argued that the formation of such composite strings would be inefficient, particularly in the presence of a large hierarchy between the two symmetry-breaking scales, due to the lack of initial correlations between the fundamental strings.
Consequently, the domain-wall problem was expected to persist even in the absence of discrete vacuum degeneracy.

The formation and evolution of such composite strings were subsequently studied in Refs.~\cite{Hiramatsu:2019tua,Hiramatsu:2020zlp}.
They do not introduce the axion potential but instead focus on the dynamics of strings.
In particular, they mainly considered a setup in which the PQ field with the larger symmetry-breaking scale carries unit gauge charge, while the other field has a smaller breaking scale and a gauge charge greater than unity.
Strings formed at the earlier transition carry multiple units of axion winding, while those formed later have unit axion winding.
In the absence of the axion potential, long-range interactions mediated by the massless axion can drive these strings to combine into composite configurations with reduced or vanishing net axion winding.
If this rearrangement proceeds efficiently before the axion potential becomes relevant, the network may become dominated by pure local strings and strings with unit axion winding.
When the axion potential turns on, these strings would have zero or one domain wall attached, respectively, for $n_\Theta=1$.
However, whether the resulting string-wall network can decay rapidly to avoid the domain-wall problem remains unclear.

An important point overlooked in the above arguments is that the domain walls themselves can drive the formation of pure local strings.
Thus, efficient formation of pure local strings before the axion potential becomes relevant is not a necessary condition for avoiding the domain-wall problem.
Even if pure local strings are not efficiently formed in the string dynamics, the domain-wall tension can eliminate the domain-wall network.
Let us consider the case where substantial populations of fundamental $\Phi_1$ and $\Phi_2$ strings remain when the axion potential becomes relevant.
Then, $n_\Theta |n_i|$ domain walls are attached to a fundamental string of $\Phi_i$. 

If $n_\Theta |n_i| > 1$ for both $i = 1$ and $2$, each fundamental string is attached to multiple domain walls, and the resulting string-wall network is expected to be long-lived, as in the conventional axion scenario with a domain-wall number larger than unity.
On the other hand, if $n_\Theta |n_i| = 1$ for at least one of $i = 1,2$, the corresponding fundamental strings act as boundaries of the network.
The attached walls can then shrink, pulling together the strings connected by them.
Through this process, we expect that the strings combine into bundles of strings with no domain walls extending outward.
These bundles carry no winding of $\Theta$ and therefore correspond to pure local strings.
If this process is sufficiently efficient, the extended domain-wall network disappears before dominating the energy density of the universe, thereby avoiding the cosmological domain-wall problem.
A large hierarchy between the two symmetry-breaking scales may delay the collapse of the domain-wall network rather than prevent it altogether, as we will discuss below.

A closely analogous dynamics has been studied in multi-axion models without a local symmetry~\cite{Higaki:2016jjh,Lee:2024toz,Lee:2025zpn}.
In the simplest two-axion system, strings associated with different PQ fields evolve independently before the explicit-breaking potential becomes relevant.
Once the potential develops, the network dynamics will be similar to the local case discussed above.
In particular, the formation of string bundles has been explicitly investigated in lattice simulations~\cite{Lee:2024toz} and has also been applied to resolving the QCD axion domain-wall problem with an additional axion~\cite{Lee:2025zpn}.
The formation of pure local strings driven by the domain-wall tension can thus be understood as the gauged counterpart of the string bundle formation in purely global multi-axion systems.
In both cases, the domain walls dynamically bring together fundamental strings whose axion windings cancel each other.

There are, however, important differences between the setups with and without a local symmetry. 
In the global case, all independent phase directions correspond to physical Nambu--Goldstone modes, and the wall-free string bundle generally retains a nonzero winding of an unbroken global symmetry. 
Thus, the resulting string bundle can be viewed as a global string with a long-range gradient field.
By contrast, in the present local model, the resulting string bundle carries only the gauge winding, $\vec{w}\propto \vec{q}$, and becomes a pure local string with no long-range axion-mediated force.
This results in a different evolution of the corresponding cosmic strings as well as emission of axions and gravitational waves.

In theories with more than two scalar fields, various composite string configurations with no domain walls extending outward are possible, including strings with both global and local components and pure local strings.
We briefly discuss such possibilities in Appendix~\ref{app: multifields}.

\section{Numerical lattice simulations}
\label{sec: lattice}

In this section, we show results of our numerical lattice simulations of the two PQ scalars with a local $U(1)$ symmetry. In particular, 
we investigate whether axion domain walls help fundamental strings combine into pure local strings.
We first evolve a string network without an axion potential. In this case, gradients of the massless axion give rise to a long-range attraction between strings with opposite axion winding, which can bind them into a pure local string~\cite{Hiramatsu:2019tua,Hiramatsu:2020zlp}.
We then evolve the same initial fields with an axion potential that turns on as the universe expands and compare how often bundles form in the two runs.

We consider the example in Fig.~\ref{fig:global_local_bundle}(b), with $\vec q=(1,-3)^{\rm T}$, $\Theta=3\theta_1+\theta_2$, and $n_\Theta=1$.
A $\Phi_1$ string carries three units of axion winding, and each $\Phi_2$ anti-string carries minus one.
One $\Phi_1$ string and three $\Phi_2$ anti-strings therefore have total winding $\vec w=\vec q$, with $k_{\rm gl}=0$ and $k_{\rm lc}=1$.
Once the potential turns on, the three walls attached to the $\Phi_1$ string can each end on a $\Phi_2$ anti-string within the bundle.

We evolve the two complex scalars and the gauge field on a two-dimensional periodic lattice in a radiation-dominated universe. The fields are assumed to be independent of the third spatial
coordinate, so that strings appear as points and domain walls
as lines on the lattice.
We denote the initial time by $t_{\rm ini}$ and set $a(t_{\rm ini})=1$ and $H(t)=m_\rho/[8a(t)^2]$, where $m_\rho$ is the common radial mass in the absence of the axion potential.
The lattice has $34560^2$ sites, comoving side length $L=540/m_\rho$, and comoving spacing $\Delta x=1/(64m_\rho)$.
We use gauge links for the spatial derivatives and a leapfrog update with conformal time step $\Delta\eta=1/(120m_\rho)$.
We take equal vacuum amplitudes $f_1=f_2=\sqrt{2} m_\rho$ and gauge coupling $g=1/\sqrt{10}$, giving a gauge boson mass $m_V=g(q_1^2 f_1^2+q_2^2 f_2^2)^{1/2}=\sqrt{2}\,m_\rho$.
We evolve both runs to $a=22.5$ when the physical lattice spacing is $a\Delta x \simeq 0.35\,m_\rho^{-1}$, and the physical side length of the box is $aL=3H^{-1}$.

In temporal gauge ($A_0=0$), we initially set the spatial gauge field, the electric field, and the scalar momenta to zero. The initial gauge charge density then vanishes everywhere, so Gauss's law is satisfied.
For each scalar field, we independently draw the Fourier coefficients of all comoving modes with $|\vec k|\leq 2\pi a(t_{\rm ini})H(t_{\rm ini})$ from the same complex Gaussian distribution and set all higher modes to zero.
Finally, we rescale each field so that $\langle |\Phi_i|^2\rangle_{\rm box}=f_i^2/2$.

In the baseline run, the axion potential vanishes throughout. In the second run, the axion potential takes the form
$V_a=\chi(a)(1-\cos\Theta)$ when the scalar fields have their vacuum amplitudes,
$|\Phi_1|=f_1/\sqrt{2}$ and $|\Phi_2|=f_2/\sqrt{2}$.
We turn it on at $a=2.75$, when $3H\simeq m_{a,0}$, where $m_{a,0}=m_\rho/20$ is the late-time axion mass.
For $2.75<a<3.25$ we set $\chi(a)/\chi_0=u^2(3-2u)$ with $u=(a-2.75)/0.5$. The potential height $\chi(a)$ is zero before this interval and equals $\chi_0$ thereafter.
The axion mass thus grows as $m_a(a)=m_{a,0}\sqrt{\chi(a)/\chi_0}$ during this period.

We locate string cores by measuring the signed winding around each elementary plaquette using gauge-covariant phase differences and the enclosed gauge flux.
To identify a bundle, we require one unit of $\Phi_1$ winding and three units of oppositely signed $\Phi_2$ winding within a square of physical half-width $5/m_V$.
On each of three nested square contours around the group, we require $\vec w=\pm\vec q$ and $|\Phi_i|>f_i/2\sqrt{2}$ for both scalars along the contour.
The enclosed magnetic flux must agree with the corresponding signed quantum $\pm 2\pi/g$ to within $25\%$ on the innermost contour and $15\%$ on each of the two outer contours.
The wider inner tolerance accounts for magnetic flux outside the smallest contour and reduces the sensitivity of the count to rounding the contour radius to an integer number of lattice spacings.
The outer contour must enclose exactly the four winding units, and each core can belong to at most one bundle.
We count a unit-winding core as an \emph{isolated string} if it belongs to no accepted bundle and the nearest other core, of either species or sign, lies at a physical distance greater than $5/m_V$. We measure distances between plaquette centers with periodic boundary conditions.
A partially formed bundle can therefore fall outside both counts.

\begin{figure*}[t!]
  \centering
  \includegraphics[width=.487\linewidth]{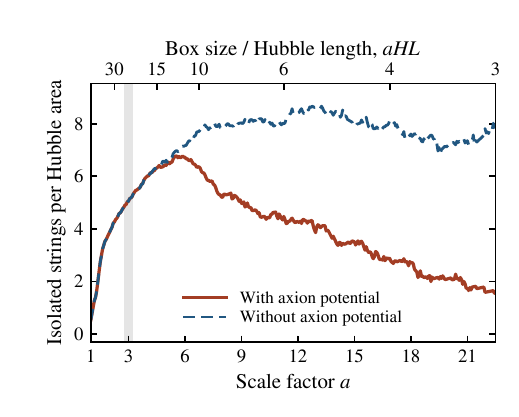}\hfill
  \includegraphics[width=.487\linewidth]{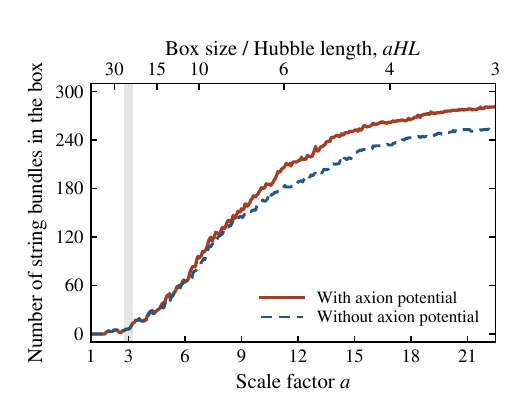}
  \caption{Number of isolated fundamental strings per Hubble area (left) and total number of pure local string bundles in the simulation box (right). Both panels count both signs of winding on the $34560^2$ lattice with $m_\rho L=540$.
  The dashed curve shows the run without the axion potential. The solid curve starts from the same initial fields and includes the potential, which grows over the shaded interval. The upper axis gives the number of Hubble lengths across the box.}
  \label{fig:local31-strings}
\end{figure*}

The left panel of Fig.~\ref{fig:local31-strings} shows the number of isolated strings per Hubble area $H^{-2}$,
\begin{equation}
  N_{\rm iso}^{H}=\frac{N_{\rm iso}}{A_{\rm phys}H^2},\qquad
  A_{\rm phys}=(aL)^2,
  \label{eq:local31-hubble-counts}
\end{equation}
where $N_{\rm iso}$ is the total number of isolated strings in the box.
The run without the axion potential has more isolated strings than that with the potential. This is because domain walls pull fundamental strings together to form pure local string bundles.

The right panel shows the total number of pure local string bundles present in the entire simulation box.
Pure local strings form in both runs, and they form slightly more efficiently in the presence of the axion potential. Note also that, in our two-dimensional simulation, the pure local strings do not exhibit scaling over the period studied, consistent with the absence of a long-range axion force between them.

\begin{figure}[t!]
  \centering
  \includegraphics[width=\linewidth,height=.28\textheight,keepaspectratio]{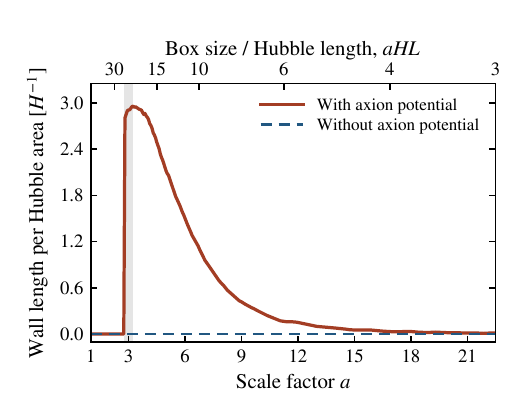}
  \caption{Physical domain-wall length per Hubble area in units of $H^{-1}$ for the runs in Fig.~\ref{fig:local31-strings}.
  The solid curve shows the run with the axion potential. The shaded interval marks its growth.
  The dashed curve is zero because there are no physical domain walls in the massless run.}
  \label{fig:local31-wall-length}
\end{figure}

We estimate the physical wall length $\ell_{\rm DW}^{\rm phys}$ by counting lattice links on which the continuously lifted phase $\Theta$ crosses an odd multiple of $\pi$ while the potential is nonzero.
We require $|\Phi_i|>f_i/2\sqrt{2}$ for both fields at both ends of the link.
We estimate the physical wall length by multiplying the total number of crossings in both link directions by $(\pi/4)\,a\Delta x$, where the factor $\pi/4$ accounts for the average over isotropically distributed wall orientations.
The wall length per Hubble area, in units of the Hubble length, is
\begin{equation}
 \ell_{\rm DW}^H=\frac{\ell_{\rm DW}^{\rm phys}}{A_{\rm phys}H}.
  \label{eq:local31-hubble-wall-length}
\end{equation}
As shown in Fig.~\ref{fig:local31-wall-length}, $\ell_{\rm DW}^H$ decreases rapidly after domain walls form, consistent with the walls pulling strings together and helping them form pure local string bundles.

\section{Application to the QCD axion}
\label{sec: QCD axion application}

So far, we have discussed the structure of strings and domain walls in a general two-field system with a local $U(1)$ symmetry.
We now describe an application of this setup to the QCD axion.
A natural realization is provided by models with two PQ scalars in which an anomaly-free linear combination of the two PQ symmetries is gauged~\cite{Fukuda:2017ylt}.
In these models, the orthogonal gauge-invariant combination corresponds to a global $U(1)$ symmetry orthogonal to the gauged one and survives as the physical QCD axion.

\subsection{Model setup}

Let us consider two complex scalar fields $\Phi_1$ and $\Phi_2$ charged under a hidden local $U(1)$ symmetry with charge assignments
\begin{align}
    q_1=b
    \ ,
    \qquad
    q_2=-a
    \ ,
\end{align}
where $a$ and $b$ are coprime positive integers.%
\footnote{%
    We may take $a,b>0$ without loss of generality, since Hermitian conjugation of $\Phi_1$ or $\Phi_2$ reverses the sign of $b$ or $a$, respectively.
}
We assume that $\Phi_1$ and $\Phi_2$ acquire nonzero VEVs of $f_1/\sqrt{2}$ and $f_2/\sqrt{2}$, respectively, at low energies and write
\begin{align}
    \Phi_1
    =
    \frac{f_1+\rho_1}{\sqrt{2}} e^{i\theta_1}
    \ ,
    \quad
    \Phi_2
    =
    \frac{f_2+\rho_2}{\sqrt{2}} e^{i\theta_2}
    \ .
\end{align}
Then, we obtain the phase combination invariant under the local $U(1)$ transformation as
\begin{align}
    \Theta
    =
    a\theta_1 + b\theta_2
    \ .
\end{align}
Equivalently, the operator $\Phi_1^a\Phi_2^b$ is invariant under the gauge transformation.

As a DFSZ-type implementation of the QCD axion~\cite{Dine:1981rt,Zhitnitsky:1980tq}, we introduce up- and down-type Higgs doublets, $H_u$ and $H_d$, which are neutral under the local $U(1)$ symmetry.
We consider a global $U(1)$ symmetry identified with the PQ symmetry and assign a PQ charge $X_\Psi$ to the fields, $\Psi = \Phi_1, \Phi_2, H_u, H_d$.
Due to the local $U(1)$ symmetry, the PQ charge assignment to $\Phi_1$ and $\Phi_2$ can be shifted by the local $U(1)$ charges, and thus $X_{\Phi_1}$ and $X_{\Phi_2}$ have a physical meaning only via the combination of $a X_{\Phi_1} + b X_{\Phi_2}$.
In the following, we choose the normalization of the PQ charge such that
\begin{align}
    a X_{\Phi_1} + b X_{\Phi_2} 
    = 
    1
    \ .
\end{align}

The Higgs fields couple to the complex scalars via
\begin{align}
    \mathcal{L}
    \supset
    -\frac{\kappa}{M^{a+b-2}}
    \Phi_1^a\Phi_2^b H_u H_d
    +
    \mathrm{h.c.}
    \ ,
    \label{eq: DFSZ coupling}
\end{align}
where $\kappa$ is a dimensionless coupling constant, and $M$ is the cutoff scale.
We set $\kappa$ to be real positive by redefining the phases of the complex scalars.
This interaction is compatible with the PQ symmetry when 
\begin{align}
    X_{H_u} + X_{H_d}
    =
    - a X_{\Phi_1} - b X_{\Phi_2}
    =
    -1
    \ .
\end{align}
After electroweak symmetry breaking, the neutral components of the Higgs fields have phase degrees of freedom, $\theta_u$ and $\theta_d$, corresponding to $H_u$ and $H_d$, respectively.
The interaction~\eqref{eq: DFSZ coupling} gives a mass to the combination $\Theta+\theta_H$, where $\theta_H \equiv \theta_u + \theta_d$.
Then, the orthogonal degree of freedom becomes the QCD axion.
In the following, we assume that $f_1$ and $f_2$ are much larger than the electroweak scale, and then the physical axion is dominated by $\Theta$.
Thus, we denote the axion simply by $\Theta$.
In a non-supersymmetric model, phase-independent couplings such as $|\Phi_1|^2|H|^2$ and $|\Phi_2|^2|H|^2$ are generically allowed.
In the following, we neglect these couplings and focus on the phase-dependent coupling. Whether the neglected couplings can naturally be small is a separate naturalness issue.

The potential generated by the QCD anomaly directly depends on $\theta_H$.
Since $\Theta + \theta_H$ is fixed to zero by Eq.~\eqref{eq: DFSZ coupling}, we can write the QCD potential as a function of $\Theta$.
Then, we consider that the potential for the QCD axion takes the form of
\begin{align}
    V_{\mathrm{QCD}}
    &=
    \chi_\mathrm{QCD}
    \left[
        1 - \cos\left(
            N_\mathrm{DFSZ}\Theta 
        \right)
    \right]
    \nonumber \\
    &=
    \chi_\mathrm{QCD}
    \left[
        1 - \cos\left(
            N_\mathrm{DFSZ} a \theta_1 
            + N_\mathrm{DFSZ} b \theta_2 
        \right)
    \right]
    \ ,
\end{align}
where $\chi_\mathrm{QCD}$ is the QCD topological susceptibility, which is suppressed at high temperatures and approaches a constant value at low temperatures.
We assume its temperature dependence as
\begin{align}
    \chi_\mathrm{QCD}(T)
    \simeq
    \left\{
        \begin{array}{ll}
            \chi_0 & \quad (T < T_\mathrm{QCD})
            \\
            \chi_0 \left( \dfrac{T}{T_\mathrm{QCD}} \right)^{-p} & \quad (T \geq T_\mathrm{QCD})
        \end{array}
    \right.
    \ ,
\end{align} 
where we shifted the origin of $\Theta$ so that the QCD potential vanishes at $\Theta = 0$. Here
we adopt $\chi_0 \simeq (75.6\,\mathrm{MeV})^4$, $T_\mathrm{QCD} \simeq 153\,\mathrm{MeV}$, and $p \simeq 8.16$~\cite{Borsanyi:2016ksw}. 
We assume a type-II two-Higgs-doublet Yukawa structure, in which $H_u$ and $H_d$ couple to the up- and down-type quarks, respectively.
For three generations and the coupling in Eq.~\eqref{eq: DFSZ coupling}, the corresponding QCD anomaly coefficient is given by $N_{\rm DFSZ}=3$.

When this potential becomes relevant, domain walls are formed around cosmic strings of the $\Phi_1$ and $\Phi_2$ fields.
For a general winding vector, 
\begin{align}
    \vec{w}
    =
    \begin{pmatrix}
        w_1 \\ w_2
    \end{pmatrix}
    \ ,
\end{align}
the domain-wall number is given by
\begin{align}
    N_\mathrm{DW}(\vec{w})
    =
    N_{\mathrm{DFSZ}}
    | a w_1 + b w_2 |
    \ .
\end{align}
For instance, when $a=3$, $b=1$, and $N_{\mathrm{DFSZ}}=3$, the domain wall numbers around fundamental strings corresponding to the $\Phi_1$ and $\Phi_2$ fields are given by
\begin{align}
    N_\mathrm{DW}(\vec{e}_1)
    =
    9
    \ ,
    \quad
    N_\mathrm{DW}(\vec{e}_2)
    =
    3
    \ ,
    \label{eq: DFSZ DW number}
\end{align}
respectively.
Here, $\vec{e}_1 \equiv (1,0)^{\mathrm{T}}$ and $\vec{e}_2 \equiv (0, 1)^{\mathrm{T}}$.
Although one $\Phi_1$ string and three $\Phi_2$ anti-strings can combine into a pure local string, such bundles need not form efficiently.
As emphasized in Refs.~\cite{Lee:2024toz,Lee:2025zpn}, strings attached to a single domain wall play a crucial role in the efficient formation of string bundles in purely global models.
Our lattice simulations in Sec.~\ref{sec: lattice} likewise show that, when each $\Phi_2$ string is attached to a single wall, turning on the axion potential enhances the formation of pure local string bundles.
In the DFSZ example considered here, each $\Phi_1$ string is attached to nine walls and each $\Phi_2$ string to three.
We therefore expect a long-lived domain-wall network to persist even if some pure local strings form.

To modify the domain-wall number, one can consider the so-called variant axion models~\cite{Peccei:1986pn,Krauss:1986wx,Geng:1988nc,Chen:2010su,Cox:2023squ}, in which the domain-wall number can be reduced to unity by modifying the Yukawa structure of the two Higgs doublets in a flavor-dependent manner.
A representative example is the top-specific variant axion model, in which the right-handed top quark couples to a different Higgs doublet from the other quarks.
Such Yukawa structures, however, do not satisfy the Glashow--Weinberg criterion for natural flavor conservation~\cite{Glashow:1976nt} and therefore generally give rise to flavor-changing neutral currents at tree level.
For studies of the flavor and astrophysical phenomenology of these models, see Refs.~\cite{Chiang:2015cba,Saikawa:2019lng,Cox:2026jfc}.
In the variant axion model, the domain-wall numbers can be reduced as
\begin{align}
    N_\mathrm{DW}(\vec{e}_1):~
    9 \to 3
    \ ,
    \quad
    N_\mathrm{DW}(\vec{e}_2):~
    3 \to 1
    \ ,
\end{align}
and one $\Phi_1$ string carries three QCD domain walls, while one $\Phi_2$ string carries one wall.
Thus, we expect that $\Phi_2$ strings become the edge of the string-wall network, and local strings are efficiently formed by the domain wall tension.
In the following subsections, we focus on this case.

Alternatively, we may introduce KSVZ-type heavy quarks~\cite{Kim:1979if,Shifman:1979if}, $\Psi_{L/R}$ coupled to $\Phi_1$ and $\Psi'_{L/R}$ coupled to $\Phi_2$:
\begin{align}
    \mathcal{L}
    \supset
    \sum_{\ell=1}^{N_1}
    y_\ell \Phi_1 \bar{\Psi}_{L \ell} \Psi_{R \ell}
    +
    \sum_{m=1}^{N_2}
    y'_m \Phi_2 \bar{\Psi}'_{L m} \Psi'_{R m}
    +
    \mathrm{h.c.}
    \ .
    \label{eq: KSVZ coupling}
\end{align}
The hidden $U(1)$ charges of the heavy quarks are chosen so that these Yukawa couplings become gauge invariant.
Then, the contribution of these fermions to the hidden $U(1)$-$SU(3)_c^2$ anomaly is proportional to
\begin{align}
    N_1 q_1 + N_2 q_2
    =
    b N_1 - a N_2
    \ ,
\end{align}
which must be zero.%
\footnote{%
    The hidden $U(1)^3$ anomaly can be canceled by introducing additional color-singlet fermions with suitable hidden $U(1)$ charges.
}
Therefore, the anomaly-free set is obtained by taking
\begin{align}
    N_1 = la
    \ ,
    \quad
    N_2 = lb
    \ ,
\end{align}
where $l$ is a positive integer.
This is the same structure as in the Barr--Seckel construction~\cite{Barr:1992qq}.
The KSVZ sector contributes to the QCD anomaly through the phase combination
\begin{align}
    N_1 \theta_1 + N_2 \theta_2
    =
    l(a\theta_1+b\theta_2)
    =
    l\Theta
    \ .
\end{align}
Thus, including both the DFSZ and KSVZ contributions, the effective QCD anomaly coefficient of $\Theta$ becomes
\begin{align}
    N_\mathrm{tot}
    =
    N_\mathrm{DFSZ} - l
    \ .
\end{align}
Note that the sign of the KSVZ contribution can be reversed by replacing $\Phi_1$ and $\Phi_2$ with $\Phi_1^\dagger$ and $\Phi_2^\dagger$ in Eq.~\eqref{eq: KSVZ coupling}. 
Thus, the KSVZ contribution can either increase or decrease the domain-wall numbers of the fundamental $\Phi_1$ and $\Phi_2$ strings compared with the pure DFSZ setup. 
However, in the post-inflationary scenario, the newly introduced heavy PQ quarks are generically produced prior to the PQ phase transition and, if sufficiently long-lived, may lead to cosmological problems, such as overclosure of the universe~\cite{DiLuzio:2016sbl,DiLuzio:2017pfr}.
To avoid such problems, we assume a variant axion model in the following.

\subsection{Cosmological implications}

Next, we discuss the cosmological implications of this model.
We assume that both $\Phi_1$ and $\Phi_2$ acquire nonzero VEVs after inflation, leading to the formation of the corresponding cosmic strings.
In general, the string tension receives contributions from the core and, when the physical axion winds around the string, a logarithmically enhanced contribution from the long-range axion gradient.
The latter contribution is absent for pure local strings.
Neglecting numerical factors and logarithmic enhancements, the tensions of elementary $\Phi_1$ and $\Phi_2$ strings are approximated as $\mu_1 \sim f_1^2$ and $\mu_2 \sim f_2^2$, respectively.

The domain-wall tension is controlled by the effective decay constant of the physical axion.
The dimensionless physical axion field can be written as
\begin{align}
    \Theta
    =
    \frac{A}{f_A}
    \ ,
\end{align}
where the canonically normalized axion field $A$ and its decay constant $f_A$ are given by
\begin{align}
    A
    &\equiv
    \frac{f_1 f_2 (a \theta_1 + b \theta_2)}
    {\sqrt{a^2 f_2^2 + b^2 f_1^2}}
    \ ,
    \qquad
    f_A
    \equiv
    \frac{f_1 f_2}
    {\sqrt{a^2 f_2^2 + b^2 f_1^2}}
    \ .
\end{align}
We parameterize the domain-wall tension by
\begin{align}
    \sigma(T)
    \simeq
    c_\sigma m_A(T)f_A^2
    \ , 
\end{align}
where $c_\sigma=8$ for the single-field case with a simple cosine potential, and we explicitly show the temperature dependence of $m_A(T) \equiv \sqrt{\chi_\mathrm{QCD}(T)}/f_A$.

As seen above, both the string and domain-wall tensions depend on the symmetry-breaking scales, $f_1$ and $f_2$.
When these scales are hierarchical, the tensions of pure local strings and domain walls are
controlled by different scales.
When $f_1 \ll f_2$ with $a=\mathcal{O}(1)$ and $b = 1$, we obtain $f_A \simeq f_1/a$, and hence the domain-wall tension is controlled by the smaller symmetry-breaking scale $f_1$.
On the other hand, since pure local strings involve windings of both $\Phi_1$ and $\Phi_2$, their tension is expected to be dominated by the larger symmetry-breaking scale and can be expressed by
\begin{align}
    \mu_\mathrm{lc}
    \simeq
    \kappa_\mathrm{lc} \pi a f_2^2
    \ ,
\end{align}
where we introduced a numerical factor $\kappa_\mathrm{lc}$.
We keep this coefficient to account for the uncertainty in the string tension, while taking $\kappa_\mathrm{lc}=\mathcal{O}(1)$ in our numerical estimates.
It is therefore possible to set $f_A$ in the range relevant for axion dark matter, while making the local-string tension large enough to produce an observable stochastic gravitational-wave background.
In the following, we explore this possibility.

\subsubsection{Network evolution}
Cosmic strings formed after the spontaneous breaking of the $U(1)$
symmetries can interact through a long-range force mediated by the
physical axion, leading to the formation of composite strings,
including pure local strings with vanishing axion winding.
The efficiency of this process depends on the gauge charges and
VEVs of the scalar fields, as well as the spatial dimensionality.
In particular, the formation of pure local strings was found to be
less efficient in three-dimensional simulations than in
two-dimensional simulations due to the more complicated
string reconnection dynamics in three spatial dimensions.
In the three-dimensional benchmark simulation of
Ref.~\cite{Hiramatsu:2020zlp}, pure local strings accounted for only
about $20\%$ of the total string length at the end of the simulation.
Our two-dimensional simulations in Sec.~\ref{sec: lattice}
also show that, in the absence of the axion potential, a substantial
population of isolated fundamental strings remains and exhibits
approximate scaling behavior.

In the following, we assume $f_2 \gg f_1$, such that $\Phi_2$
strings form well before $\Phi_1$ strings.
In this case, the formation of pure local strings requires
multiple heavy $\Phi_2$ strings to combine with a single light
$\Phi_1$ string.
The formation of such composite strings through long-range
interactions alone is expected to be inefficient, as also found
in the numerical simulations of Ref.~\cite{Hiramatsu:2020zlp}
for a similar hierarchy of VEVs and gauge charges.
Motivated by these numerical results, we assume that the
population of strings carrying nonzero physical axion winding
exhibits approximate scaling when the QCD axion potential
becomes relevant.%
\footnote{%
    We neglect friction due to the surrounding plasma throughout this work.
    In particular, Aharonov--Bohm scattering of thermally populated $\Phi_1$ particles off $\Phi_2$ strings may induce friction between the two phase transitions~\cite{Alford:1988sj,Martins:1996jp} (see also Ref.~\cite{Hook:2026grn} for friction due to axion-fermion couplings).
    Such friction is expected to become negligible well before the QCD epoch for the symmetry-breaking scales of interest.
}

For a scaling network, the energy density of cosmic strings can be estimated as
\begin{align}
    \rho_{\mathrm{str},\alpha}(t)
    \sim
    \xi_{\alpha} \frac{\mu_{\alpha}}{t^2}
    \ ,
\end{align}
where $\mu_{\alpha}$ denotes the tension of the corresponding strings, $\xi_{\alpha}$ parametrizes their abundance per Hubble volume, and $\alpha$ is the label for the string configurations including composite strings.
The string tensions depend on the winding numbers, the scalar VEVs, and the gauge and scalar couplings, as discussed above.

When the QCD axion potential becomes relevant, domain walls form and become attached to strings carrying nonzero axion winding.
The domain walls begin to form at $T \simeq T_\mathrm{osc}$ when the axion mass becomes comparable to the Hubble expansion rate,
\begin{align}
    m_A(T_\mathrm{osc})
    \sim
    H(T_\mathrm{osc})
    \ .
\end{align}
In the scaling regime, the energy density of the wall network can be parametrized as
\begin{align}
    \rho_\mathrm{wall}(t)
    \sim
    \mathcal{A}_\mathrm{w}
    \frac{\sigma(T)}{t}
    \ ,
\end{align}
where $\mathcal{A}_\mathrm{w}$ is an area parameter characterizing the wall area per Hubble volume.
As discussed above, we assume that the total length of strings with axion windings follows the scaling law when the QCD potential becomes relevant.
Since domain walls are formed around these strings, we expect the wall network to approach an approximately scaling configuration within a relatively short time after its formation.
We therefore assume $\mathcal{A}_{\mathrm{w}}=\mathcal{O}(1)$ once domain walls are formed.

\begin{figure}[t]
    \centering
    \includegraphics[width=.8\textwidth]{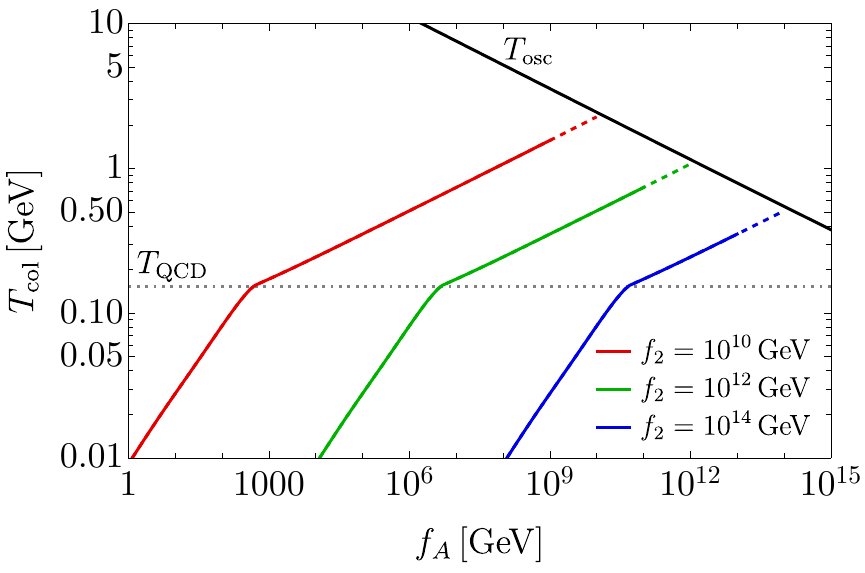}
    \caption{%
        Dependence of $T_\mathrm{col}$ on the effective axion decay constant, $f_A$, for various values of $f_2$.
        We show the regions for $0.1 < f_A/f_2 < 1$ with dashed lines.
        The black line denotes $T_\mathrm{osc}$, and the gray dotted line denotes $T_\mathrm{QCD}$.
        We used $c_\mathrm{col}\kappa_2 = 4$.
    }
    \label{fig: Tcol}
\end{figure}

When the domain-wall tension force overcomes the restoring force by the string tensions, the string-wall network is rearranged by the domain-wall tension.
In the scaling regime, cosmic strings have a characteristic curvature radius of order the Hubble radius.
Then, the restoring force due to string tension is given by $\sim \mu H$, whereas the force induced by the domain-wall tension is given by $\sim \sigma$.
Therefore, the domain walls can substantially modify the string dynamics when
\begin{align}
    \frac{\sigma(T)}{H}
    \gtrsim
    \mu_2
    \equiv 
    \kappa_2 \pi f_2^2
    \ ,
\end{align}
where $\kappa_2$ is a numerical factor for the tension of a fundamental $\Phi_2$ string.
Since the $\Phi_2$ strings, which are much heavier than $\Phi_1$ strings due to $f_2 \gg f_1$, must be gathered to form pure local strings, we use $\mu_2$ for the right-hand side rather than the tension for a fundamental $\Phi_1$ string. 
Then, the characteristic temperature $T_\mathrm{col}$ at which the domain-wall tension drives domain walls to collapse can be estimated from
\begin{align}
    \sigma(T_\mathrm{col})
    \simeq
    c_\mathrm{col}
    \mu_2
    H(T_\mathrm{col})
    \ ,
    \label{eq: collapse condition}
\end{align}
where $c_\mathrm{col}$ is a phenomenological coefficient of order unity. 
The coefficient $c_{\rm col}$ accounts for the finite time required for the strings to accelerate and rearrange under the domain-wall tension.
Indeed, from our numerical results shown in Figs.~\ref{fig:local31-strings} and \ref{fig:local31-wall-length}, the effects of the domain-wall tension become significant around $a \approx 6$, suggesting $c_\mathrm{col} \kappa_2 \approx 4$.
In the following, we assume that the domain-wall tension efficiently combines the remaining axion-winding strings into pure local strings, leading to the disappearance of the extended domain-wall network around $T = T_\mathrm{col}$. 
In the radiation-dominated era, the Hubble parameter is given by
\begin{align}
    H(T)
    =
    \sqrt{\frac{\pi^2 g_*(T)}{90}}
    \frac{T^2}{M_{\mathrm{Pl}}}
    \ ,
\end{align}
where $M_\mathrm{Pl} \simeq 2.4 \times 10^{18}$\,GeV is the reduced Planck mass, and $g_*$ is the relativistic degree of freedom for the energy density. 
Then, Eq.~\eqref{eq: collapse condition} gives
\begin{align}
    T_\mathrm{col}
    \simeq
    \left\{
        \begin{array}{ll}
            \left(
                \sqrt{
                    \dfrac{90}{\pi^2 g_*(T_\mathrm{col})}
                }
                \dfrac{
                c_\sigma m_{A,0} f_A^2
                M_\mathrm{Pl} 
                }{
                c_\mathrm{col}\mu_2
                }
            \right)^{1/2}
            &
            \quad (T_\mathrm{col} < T_\mathrm{QCD})
        \vspace{2mm} \\ 
            \left(
                \sqrt{
                    \dfrac{90}{\pi^2 g_*(T_\mathrm{col})}
                }
                \dfrac{
                c_\sigma m_{A,0} f_A^2
                M_\mathrm{Pl} T_{\mathrm{QCD}}^{p/2}
                }{
                c_\mathrm{col}\mu_2
                }
            \right)^{1/(2+p/2)}
            &
            \quad (T_\mathrm{col} > T_\mathrm{QCD})
        \end{array}
    \right.
    \ ,
\end{align}
where $m_{A,0} \equiv \sqrt{\chi_0}/f_A$ denotes the zero-temperature QCD axion mass.
Note that $T_\mathrm{col} \ll T_\mathrm{osc}$ holds as long as $f_1 \ll f_2$.
We show the dependence of $T_\mathrm{col}$ on $f_A$ for various values of $f_2$ in Fig.~\ref{fig: Tcol}.
In the numerical evaluation, we adopt the standard cosmological expansion history, including the temperature dependence of the effective relativistic degrees of freedom~\cite{Saikawa:2018rcs}.

\subsubsection{Axion production from domain wall collapse}

The domain-wall network is expected to radiate axions during its evolution in the scaling regime as well as during its subsequent collapse.
We assume that most of the domain-wall energy is converted into axions, neglecting other emission channels such as gauge fields and gravitational waves.
We estimate the resulting relic abundance following the standard treatment of axion production from collapsing string-wall networks~\cite{Hiramatsu:2012gg,Hiramatsu:2012sc,Kawasaki:2014sqa}.

The characteristic energy of axions emitted from collapsing domain walls is parameterized as
\begin{align}
    \bar{\omega}_a
    =
    \tilde{\epsilon}_a m_A(T_\mathrm{col})
    \ ,
\end{align}
where $\tilde{\epsilon}_a$ represents the mean energy in units of the axion mass at the time of emission.
Numerical studies of conventional axion string-wall systems indicate that axions emitted from collapsing walls are typically mildly relativistic, i.e., $\tilde{\epsilon}_a = \mathcal{O}(1)$~\cite{Hiramatsu:2012gg,Hiramatsu:2012sc,Kawasaki:2014sqa}.

Using the wall energy density around the collapse time, the number density of the emitted axions is estimated as
\begin{align}
    n_a^\mathrm{wall}(T_\mathrm{col})
    &\sim
    \frac{
        \eta_a \rho_{\mathrm{wall}}(T_{\mathrm{col}})
    }{
        \bar{\omega}_a
    }
    =
    \frac{
        \eta_a \mathcal{A}_\mathrm{w}
        \sigma(T_\mathrm{col})
    }{
        \tilde{\epsilon}_a
        m_A(T_\mathrm{col})
        t_\mathrm{col}
    }
    \ ,
\end{align}
where $\eta_a$ is an effective efficiency parameter that accounts for the fraction of the released energy converted into axions.
Using $t_\mathrm{col} \simeq 1/(2H_\mathrm{col})$ during radiation domination, the ratio of the axion number density to the entropy density becomes
\begin{align}
    \frac{n_a^\mathrm{wall}}{s}
    &\sim
    \frac{
        2\eta_a \mathcal{A}_\mathrm{w}
        \sigma(T_\mathrm{col})
        H(T_\mathrm{col})
    }{
        \tilde{\epsilon}_a
        m_A(T_\mathrm{col})
        s(T_\mathrm{col})
    }
    \simeq
    \frac{
        2c_\sigma\eta_a\mathcal{A}_\mathrm{w}
        f_A^2 H(T_\mathrm{col})
    }{
        \tilde{\epsilon}_a
        s(T_\mathrm{col})
    }
    \ ,
    \label{eq: axion number to entropy}
\end{align}
where the total entropy density is given by
\begin{align}
    s(T)
    =
    \frac{2\pi^2}{45} g_{*s}(T)T^3
    \ ,
\end{align}
with $g_{*s}$ being the relativistic degree of freedom for the entropy density.
Assuming that the comoving axion number is conserved after production, the present relic abundance of the axion is given by
\begin{align}
    \frac{\rho_a}{s}
    &\sim
    \frac{
        2c_\sigma\eta_a\mathcal{A}_\mathrm{w}
        m_{A,0} f_A^2 H(T_\mathrm{col})
    }{
        \tilde{\epsilon}_a
        s(T_\mathrm{col})
    }
    \ ,
    \nonumber \\
    &\sim
    0.44\,\mathrm{eV}
    \left(
        \frac{\eta_a\mathcal{A}_\mathrm{w}}
        {\tilde{\epsilon}_a}
    \right)
    \left(
        \frac{c_\sigma}{8}
    \right)
    \left(
        \frac{f_A}{7 \times 10^{9}\,\mathrm{GeV}}
    \right)
    \left(
        \frac{0.1\,\mathrm{GeV}}{T_\mathrm{col}}
    \right)
    \left(
        \frac{g_*(T_\mathrm{col})}{20}
    \right)^{1/2}
    \left(
        \frac{20}{g_{*s}(T_\mathrm{col})}
    \right)
    \ .
    \label{eq: axion abundance}
\end{align}

The dependence of Eq.~\eqref{eq: axion abundance} on $T_\mathrm{col}$ shows that the axion abundance increases if the disappearance of the domain-wall network is delayed. 
Since a larger $f_2$ generally increases the effective tension of the strings that must be rearranged, it will delay the collapse of domain walls and enhance the resulting axion abundance.
We emphasize that Eq.~\eqref{eq: axion abundance} estimates only the contribution associated with the disappearance of the domain walls.
The total axion abundance also receives contributions from the conventional misalignment mechanism and axion radiation from strings before domain-wall formation.
We regard Eq.~\eqref{eq: axion abundance} as an order-of-magnitude estimate rather than a precise prediction of the total dark-matter abundance.

\begin{figure}[t]
    \centering
    \includegraphics[width=.8\textwidth]{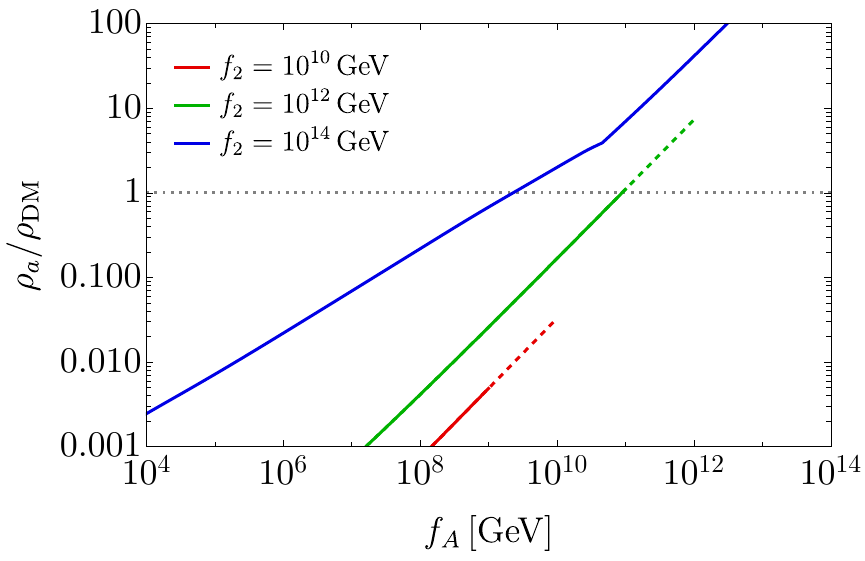}
    \caption{%
        Dark matter fraction of the axion produced by the domain wall collapse as a function of $f_A$.
        We take $\eta_a\mathcal{A}_w/\tilde{\epsilon}_a=1$, $c_\sigma=8$, and $c_\mathrm{col}\kappa_2 = 4$.
    }
    \label{fig: DM}
\end{figure}

We show the axion abundance in Fig.~\ref{fig: DM}.
The figure illustrates the parameters with which axions produced during the disappearance of the domain walls can account for part or all of dark matter.
The axion abundance increases with both $f_2$ and $f_A$.
A larger $f_2$ increases the string tension, leading to domain-wall collapse at a lower temperature.
A larger $f_A$ increases both the domain-wall tension and the collapse temperature.
The interplay between these effects gives rise to a positive power-law dependence of the axion abundance on $f_A$.
As a result, the produced axions can account for all of the dark matter for $f_2 \gtrsim 10^{12}$\,GeV and $f_A \lesssim 10^{11}$\,GeV, while maintaining the hierarchy $f_A/f_2 < 0.1$. 

\subsubsection{Gravitational wave production from pure local strings}

After the collapse of domain walls, a network of pure local strings remains.
As in the case of conventional local cosmic strings, the surviving network is expected to evolve toward the scaling regime~\cite{Albrecht:1984xv,Bennett:1987vf,Allen:1990tv,Martins:1996jp}.
In the scaling regime, long strings continuously produce closed loops through intersections, which subsequently oscillate and radiate gravitational waves~\cite{Vilenkin:1981bx,Hogan:1984is,Vachaspati:1984gt,Accetta:1988bg,Caldwell:1991jj,Damour:2000wa,Damour:2001bk}.
In the present scenario, we expect the surviving pure local-string network to undergo a similar evolution.

In the hierarchical regime of interest, the dimensionless tension of pure local strings is estimated as
\begin{align}
    G\mu_{\mathrm{lc}}
    &=
    \frac{\mu_{\mathrm{lc}}}{8\pi M_{\mathrm{Pl}}^2}
    \simeq
    6.3\times 10^{-10} 
    \frac{\kappa_\mathrm{lc} a}{3}
    \left(
        \frac{f_2}{10^{14}\,\mathrm{GeV}}
    \right)^2
    \ ,
\end{align}
where $G$ is the gravitational constant.

To estimate the stochastic gravitational-wave background, we adopt the standard Nambu--Goto loop prescription, assuming that string loops lose energy predominantly through gravitational-wave emission.%
\footnote{%
    Field-theory simulations indicate that massive-particle emission can be an important energy-loss channel for local-string loops~\cite{Hindmarsh:2022awe,Baeza-Ballesteros:2024sny}.
}
The gravitational-wave power emitted by a loop is given by $P_{\mathrm{GW}}=\Gamma G\mu_{\mathrm{lc}}^2$, with $\Gamma\simeq 50$~\cite{Blanco-Pillado:2017oxo}. 
We further assume that loops produced at time $t_i$ have an initial length $\ell_i=\alpha t_i$, taking $\alpha\simeq 0.1$~\cite{Blanco-Pillado:2013qja}.
Then, their length evolves as
\begin{align}
    \ell(t;t_i)
    =
    \alpha t_i - \Gamma G \mu_\mathrm{lc} (t-t_i)
    \ ,
\end{align}
until the loop disappears.
From this relation, the formation time of a loop with length $\ell$ at time $t$ is given by
\begin{align}
    t_i(\ell,t)
    =
    \frac{\ell + \Gamma G \mu_\mathrm{lc}t}{\alpha + \Gamma G \mu_\mathrm{lc}}
    \ .
\end{align}

For simplicity, we assume that the surviving pure local-string network reaches the scaling regime immediately after the domain walls collapse at $t = t_\mathrm{col}$ and consider only loops produced after this time.
The production rate of large loops per unit physical volume is parameterized as~\cite{Cui:2018rwi}
\begin{align}
    \left. \frac{\mathrm{d} n}{\mathrm{d} t_i}\right|_\mathrm{prod}
    =
    \frac{\mathcal{F}_\alpha C_\mathrm{eff}(t_i)}{\alpha t_i^4}
    \ ,
\end{align}
where $C_\mathrm{eff}(t_i)$ is the dimensionless loop-production efficiency of the scaling network, and $\mathcal{F}_\alpha \simeq 0.1$ denotes the energy fraction carried by large loops among all newly formed loops~\cite{Blanco-Pillado:2013qja}.
We adopt $C_{\mathrm{eff}}=5.4$ and $0.39$ for loops produced during radiation and matter domination, respectively, as estimated using the velocity-dependent one-scale model~\cite{Cui:2018rwi}.

Taking into account the dilution of the loop number density due to cosmic expansion, the number density of loops per $\ell$ at time $t$ is given by
\begin{align}
    \frac{\mathrm{d}n(\ell,t)}{\mathrm{d} \ell}
    =
    \left. 
    \frac{\mathcal{F}_\alpha C_\mathrm{eff}(t_i)}{\alpha (\alpha + \Gamma G \mu_\mathrm{lc}) t_i^4}
    \left( \frac{a(t_i)}{a(t)} \right)^3
    \right|_{t_i = t_i(\ell,t)}
    \ .
\end{align}
This expression applies to loops satisfying $t_\mathrm{col} \leq t_i(\ell,t) \leq t$ and $\ell>0$. 
Otherwise, the number density is taken to be zero.

A string loop with length $\ell$ emits gravitational waves in the $k$-th harmonic at a frequency
\begin{align}
    \tilde{f} = \frac{2k}{\ell}
    \ .
\end{align}
Taking into account the cosmological redshift, the length of a loop emitting gravitational waves at time $\tilde{t}$ that contribute to the observed frequency $f$ is given by
\begin{align}
    \tilde{\ell}^{(k)}
    =
    \frac{2k}{f}\frac{a(\tilde{t})}{a_0}
    \ .
\end{align}
Assuming that gravitational-wave emission is dominated by cusps on the loops, the power emitted in the $k$-th harmonic is given by
\begin{align}
    P_k 
    =
    \Gamma_k G \mu_\mathrm{lc}^2
    \ ,
\end{align}
with 
\begin{align}
    \Gamma_k \equiv \frac{k^{-4/3}}{\zeta(4/3)} \Gamma
    \ , \quad 
    \sum_{k=1}^\infty \Gamma_k = \Gamma
    \ .
\end{align}

The gravitational-wave energy spectrum at the current time is obtained by summing over all harmonics and integrating over the emission time $\tilde{t}$,
\begin{align}
    \frac{\mathrm{d}\rho_\mathrm{GW}(t_0)}{\mathrm{d} f}
    =
    \sum_{k=1}^\infty P_k
    \int_{t_\mathrm{col}}^{t_0} \mathrm{d} \tilde{t} \,
    \left( \frac{a(\tilde{t})}{a_0} \right)^4
    \left|\frac{\mathrm{d}\tilde{\ell}^{(k)}}{\mathrm{d}f}\right|
    \left. \frac{\mathrm{d}n(\ell,\tilde{t})}{\mathrm{d} \ell} \right|_{\ell = \tilde{\ell}^{(k)}}
    \ ,
\end{align}
where the formation time of a loop contributing to the observed frequency $f$ through the $k$-th harmonic at time $\tilde{t}$ is given by
\begin{align}
    t_i^{(k)}
    \equiv 
    t_i(\tilde{\ell}^{(k)},\tilde{t})
    =
    \frac{1}{\alpha + \Gamma G \mu_\mathrm{lc}}
    \left( 
        \frac{2k}{f}\frac{a(\tilde{t})}{a(t_0)} 
        + \Gamma G \mu_\mathrm{lc} \tilde{t} 
    \right)
    \ .
\end{align}
Consequently, we obtain the gravitational-wave energy density spectrum as~\cite{Cui:2018rwi}
\begin{align}
    \Omega_{\mathrm{GW},0}(f)
    &\equiv 
    \frac{1}{\rho_{c,0}} 
    \frac{\mathrm{d}\rho_\mathrm{GW}(t_0)}{\mathrm{d} \ln f}
    \nonumber \\
    &=
    \frac{2 \mathcal{F}_\alpha G \mu_\mathrm{lc}^2}
    {\rho_{c,0} f \alpha(\alpha+\Gamma G\mu_{\mathrm{lc}})}
    \sum_{k=1}^{\infty} k\Gamma_k
    \int_{t_\mathrm{col}}^{t_0}
    \mathrm{d}\tilde{t} \,
    \left(
        \frac{a(\tilde{t})}{a_0}
    \right)^5
    \left(\frac{a(t_i^{(k)})}{a(\tilde{t})}\right)^3
    \frac{ C_{\mathrm{eff}}(t_i^{(k)})}
    {t_i^{(k)4}}
    \Theta(t_i^{(k)}-t_\mathrm{col})
    \Theta(\tilde{t} - t_i^{(k)})
    \ .
\end{align}

In addition to the contribution from pure local strings, gravitational waves are emitted from the local-string network formed before the second symmetry-breaking transition~\cite{Mupo:2025ner}.
When $\Phi_2$ first acquires a nonzero VEV, the hidden local $U(1)$ symmetry is spontaneously broken, and the resulting $\Phi_2$ strings behave as local strings.
When $\Phi_1$ subsequently acquires a nonzero VEV, the physical global $U(1)$ symmetry is also spontaneously broken, and strings with nonzero axion winding develop long-range axion gradients.
We estimate gravitational waves produced during the first stage of local-string evolution using the same prescription as above, replacing the string tension $\mu_\mathrm{lc}$ with $\mu_2$ and restricting both the loop formation time and the emission time to the interval between the two symmetry-breaking transitions.
For simplicity, we identify the temperatures of these transitions with the corresponding VEVs, $f_2$ and $f_1$.
During this period, $\Phi_2$ strings carry a fractional magnetic flux and may experience significant friction due to Aharonov--Bohm scattering of thermally populated $\Phi_1$ particles~\cite{Alford:1988sj}.
The resulting high-frequency spectrum is therefore subject to uncertainties associated with this friction~\cite{Mukovnikov:2024zed} and possible gravitational-wave emission from these loops after the second transition, both of which we neglect.

\begin{figure}[t]
    \centering
    \includegraphics[width=.48\textwidth]{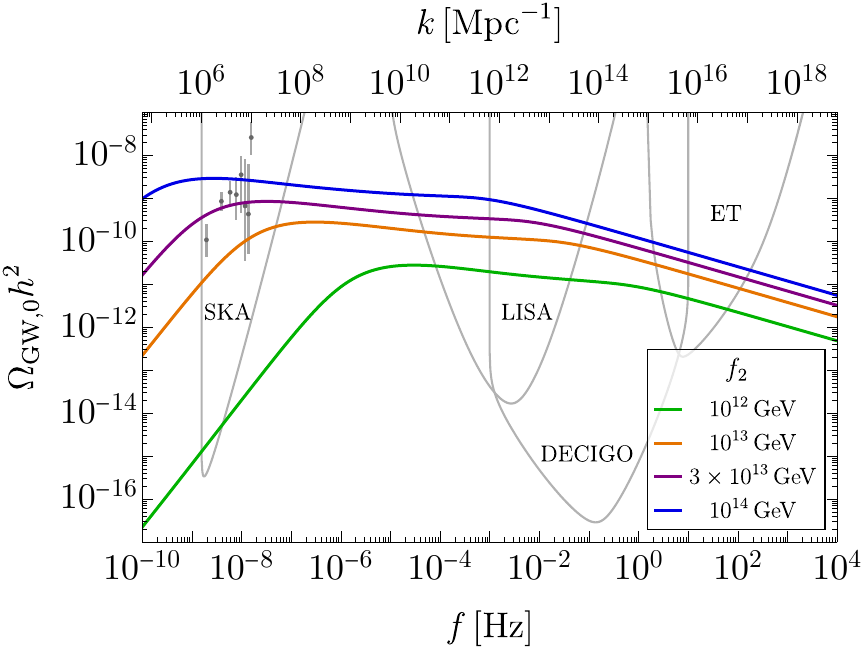}
    \includegraphics[width=.48\textwidth]{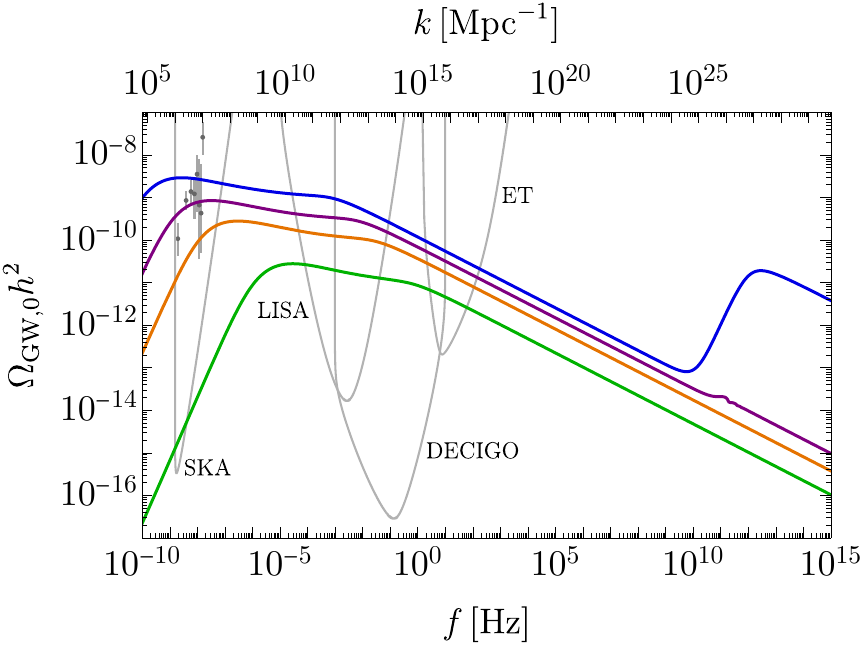}
    \caption{%
        Gravitational wave spectrum radiated from string networks.
        The left panel focuses on the low-frequency contribution from the pure local strings, while the right panel shows the spectra over a wider frequency range, including the high-frequency contribution from $\Phi_2$ strings.
        We used $\kappa_\mathrm{lc} = 1$, $\kappa_2 = 1$, $c_\mathrm{col} = 4$, and $f_A = 10^{10}$\,GeV.
        The gray lines represent the future sensitivities of the Square Kilometre Array (SKA)~\cite{Janssen:2014dka,Weltman:2018zrl}, the Laser Interferometer Space Antenna (LISA)~\cite{LISA:2017pwj}, the DeciHertz Interferometer Gravitational-Wave Observatory (DECIGO)~\cite{Kawamura:2006up}, and the Einstein Telescope (ET)~\cite{Hild:2010id}, taken from Ref.~\cite{Schmitz:2020syl}.
        The gray dots with error bars on the nHz scale represent the result of the NANOGrav 15\,yr data set~\cite{NANOGrav:2023gor}.
    }
    \label{fig: GW}
\end{figure}

The resulting spectra for different values of $f_2$ are shown in Fig.~\ref{fig: GW}.
For $f_2 \gtrsim 3 \times 10^{13}$\,GeV, the predicted gravitational wave spectra are in tension with the NANOGrav 15-year data~\cite{NANOGrav:2023gor}.
For smaller values of $f_2$, the GW signal is too weak to account for the NANOGrav observation but can still be probed by future gravitational wave experiments.
This is consistent with previous studies showing that the standard stable local-string scenario is disfavored as an explanation of the NANOGrav signal~\cite{NANOGrav:2023hvm}.
For the contribution from pure local strings, $f_2$ affects both the amplitude and shape of the GW spectrum through $\mu_{\mathrm{lc}}$ and $T_{\mathrm{col}}$, while $f_A$ enters only through $T_{\mathrm{col}}$ and thus affects mainly the high-frequency tail of the gravitational wave spectrum.
In the right panel of Fig.~\ref{fig: GW}, we show the gravitational-wave spectrum for a wider frequency range.
A distinct high-frequency peak appears for $f_2=10^{14}\,\mathrm{GeV}$, while only a small feature is visible for $f_2=3\times10^{13}\,\mathrm{GeV}$.
For smaller values of $f_2$, the additional contribution is negligible compared with that from pure local strings.
Despite the comparable string tensions in the two stages, the high-frequency contribution is significantly suppressed due to the limited duration of the first stage of local-string evolution.
For small values of $f_2$, the loop lifetime is much longer than the duration of this stage.
As a result, the gravitational-wave emission from the accumulated loops is cut off before the usual plateau develops.

Combining the estimates above, we can identify the parameter region where the produced axions can account for all of the dark matter while the surviving local strings produce potentially observable gravitational waves: $10^{12}\,\mathrm{GeV} \lesssim f_2 \lesssim 10^{13}\,\mathrm{GeV}$ and $10^{10}\,\mathrm{GeV} \lesssim f_A \lesssim 10^{11}\,\mathrm{GeV}$.
Although this estimate is subject to uncertainties in the numerical evaluation of the relevant dynamics, it illustrates the possibility of realizing QCD axion dark matter together with a potentially observable gravitational-wave signal in this scenario.

Between the second transition and domain-wall formation, strings with nonzero axion winding are expected to dominate the network and radiate mainly into massless axions, suppressing their gravitational-wave emission.
Thus, we neglect this contribution and focus on gravitational waves from strings without domain walls.

After domain-wall formation, the scaling evolution and collapse of the string-wall network provide another possible source of gravitational waves.
Following the conventional estimate for collapsing domain walls~\cite{Hiramatsu:2013qaa}, the peak amplitude at $t_\mathrm{col}$ is estimated as
\begin{align}
    \Omega_\mathrm{GW}^\mathrm{wall,peak}
    (t_\mathrm{col})
    &\sim
    \frac{8\pi}{3}
    \tilde{\epsilon}_\mathrm{GW}
    \mathcal{A}_\mathrm{w}^2
    \left(
        \frac{G\sigma(T_\mathrm{col})}
        {H(T_\mathrm{col})}
    \right)^2
    \ ,
\end{align}
with a characteristic frequency at the current time
\begin{align}
    f_{\mathrm{peak},0}^\mathrm{wall}
    \sim
    \frac{a(t_{\mathrm{col}})}{a_0}
    H(T_{\mathrm{col}})
    \ ,
\end{align}
where $\tilde{\epsilon}_\mathrm{GW}$ characterizes the efficiency of gravitational-wave emission.
Using the approximate collapse condition $\sigma(T_\mathrm{col})\sim\mu_2 H(T_\mathrm{col})$, the gravitational-wave energy fraction at the collapse time is suppressed by $(G\mu_2)^2$.
Taking into account the redshift since production, the present-day peak amplitude is strongly suppressed.
However, this estimate involves uncertainties since domain walls in our model disappear through string rearrangement rather than the conventional domain-wall annihilation.

\section{Conclusions}
\label{sec: conclusion}

So far, we have focused on the scenario in which both scalar fields acquire their VEVs after inflation, referred to as the post-post scenario in Ref.~\cite{Lee:2024toz}.
Another possibility is the pre-post scenario, in which one scalar field acquires its VEV before inflation and the other after inflation.
This possibility has been studied in the context of both gauged PQ models~\cite{Fukuda:2018oco,Ibe:2018hir} and purely global multi-axion models~\cite{Lee:2024toz}.

For instance, if $f_2 \gg f_1$, $\Phi_2$ may acquire its VEV before inflation, whereas $\Phi_1$ acquires its VEV after inflation.
Assuming that the symmetry associated with $\Phi_2$ is not restored after inflation, only the fundamental $\Phi_1$ strings are formed after inflation.
In this case, the number of domain walls attached to each fundamental string is given by $n_\Theta |n_1|$.
If $n_\Theta |n_1|=1$, the string-wall network is unstable and decays, irrespective of the number of domain walls that would be attached to a $\Phi_2$ string.
For a sufficiently large hierarchy between the two VEVs, the axion abundance produced by the decay of the string-wall network is expected to be comparable to that in the conventional single-field axion model with $N_{\rm DW}=1$.

On the other hand, if $n_\Theta |n_1|>1$, the resulting string-wall network is expected to be long-lived.
Interestingly, the domain-wall problem may arise in the pre-post scenario even when it can be avoided in the post-post scenario with the same model parameters.
This is because the $\Phi_2$ strings, which would otherwise act as boundaries of the domain-wall network and facilitate the formation of pure local strings, are inflated away.
Thus, inflating away a subset of cosmic strings does not necessarily alleviate the domain-wall problem in theories with multiple PQ fields.
This observation was previously made in purely global multi-axion models~\cite{Lee:2024toz} and applies equally to the gauged scenario considered in this paper.

We have studied cosmic strings and domain walls in a theory with two complex scalar fields charged under a local $U(1)$ symmetry. 
Our main observation is that the string bundles formed in purely global multi-axion models have a natural counterpart in theories with a local symmetry: gauging the $U(1)$ symmetry associated with the remaining massless axion turns global string bundles into pure local strings.
When both scalars acquire nonzero VEVs, one combination of their phases is absorbed by the gauge field, while a gauge-invariant combination remains as a physical Nambu--Goldstone mode, identified with the axion.
Cosmic strings are characterized by the winding numbers of the two scalar fields and can carry both local and global components.
In particular, strings with winding vectors proportional to the gauge-charge vector are pure local strings with no winding of the physical axion.

When an explicit-breaking potential for the axion becomes relevant, domain walls form and attach to strings according to their axion winding.
Once the force exerted by the domain walls overcomes the restoring force due to the string tensions, it drives the rearrangement of the string-wall network.
In particular, if fundamental strings of at least one species have a single domain wall attached, they can act as boundaries of the wall network.
Consequently, the shrinking walls can pull strings together to form composite strings with no domain walls extending outward, just as in purely global multi-axion models~\cite{Lee:2024toz,Lee:2025zpn}.
In the present setup, however, the resulting string bundles are pure local strings.
Thus, even if pure local strings are not efficiently formed during the preceding string evolution, the subsequent domain-wall dynamics can facilitate their formation and the disappearance of extended domain walls.
Our lattice simulations explicitly demonstrate this effect.
While the underlying mechanism of domain-wall elimination is essentially the same in the global and local scenarios, the nature of the surviving strings is qualitatively different.
Unlike global string bundles, pure local strings carry no long-range physical Nambu--Goldstone gradients and behave like local strings in the conventional Abelian Higgs model.

One of the motivations for the present work comes from our previous solution to the QCD axion domain-wall problem based on an additional massless (or extremely light) axion~\cite{Lee:2025zpn}.
In that scenario, the QCD domain walls are confined within string bundles carrying the winding of the additional axion.
For this mechanism to work, however, the global $U(1)$ symmetry associated with the additional axion must be of sufficiently high quality, since its explicit breaking can lead to the formation of additional domain walls attached to the string bundles.
Promoting this global symmetry to a local $U(1)$ symmetry provides a natural way to address this quality issue while preserving the mechanism of domain-wall elimination through string bundle formation.

We have presented a concrete QCD axion realization of this gauged scenario by introducing two PQ scalars charged under a hidden local $U(1)$ symmetry and coupling them to a DFSZ-type Higgs sector.
By adopting a variant axion model, the effective QCD anomaly coefficient can be reduced so that fundamental strings of one species have a single domain wall attached.
These strings can then act as boundaries of the string-wall network, facilitating the formation of pure local strings.
We have also discussed the cosmological implications of this mechanism.
Axions emitted during domain-wall disappearance can account for the observed dark matter abundance.
Furthermore, unlike the global string bundles in our previous scenario~\cite{Lee:2025zpn}, the resulting pure local strings do not radiate massless axions and can therefore radiate gravitational waves more efficiently.
Consequently, an observable gravitational-wave signal can be obtained at smaller string tensions and hence at lower symmetry-breaking scales, making it easier to realize the scenario in which both symmetry-breaking transitions occur after inflation.
Gauging the symmetry associated with the additional axion thus not only addresses the symmetry quality issue but also turns the remnants of domain-wall elimination into potentially observable sources of gravitational waves.

\acknowledgments
This work was supported by JSPS KAKENHI Grant Numbers 24K17039 (K.M.),
25H02165 (F.T.), and 26K00695 (F.T.), by the World Premier International
Research Center Initiative (WPI), MEXT, Japan, and by COST Action
COSMIC WISPers CA21106.

\appendix

\section{Axions in multi-field theories with local \texorpdfstring{$U(1)$}{U(1)} symmetries}
\label{app: multifields}

In this appendix, we extend the discussion in the main text to theories with three or more scalar fields.
In particular, we consider cases in which both local and global $U(1)$ symmetries remain even after an axion potential develops.

In general, we can consider $N$ complex scalar fields charged under $r$ independent local $U(1)$ symmetries.
When all scalar fields acquire nonzero VEVs, the Higgs mechanism removes $r$ angular degrees of freedom, leaving $N-r$ physical angular directions.
In the absence of phase-dependent potentials, these correspond to massless Nambu--Goldstone modes associated with global $U(1)$ symmetries.
Gauge-invariant potential terms can give masses to some of these modes, while the remaining global symmetries may be preserved with high quality.
Consequently, a composite string with no domain walls attached is not necessarily a pure local string, since it may still carry winding of the remaining massless modes.

As a concrete example, let us consider a setup with three complex scalar fields, $\Phi_1$, $\Phi_2$, and $\Phi_3$, charged under a single local $U(1)$ symmetry.
We denote their gauge charges by $q_1$, $q_2$, and $q_3$, respectively.
When all three fields acquire nonzero VEVs, two independent gauge-invariant angular directions remain as physical Nambu--Goldstone modes.
We consider a single axion potential of the form
\begin{align}
    V
    =
    \Lambda^4
    \left(
        1-\cos\Theta
    \right)
    \ ,
\end{align}
where
\begin{align}
    \Theta
    =
    \sum_i n_i\theta_i
    \ ,
    \quad
    \sum_i n_iq_i
    =
    0
    \ .
\end{align}
Here, $n_i$ are integers, and we assume that there are no other phase-dependent terms in the potential.
This potential gives a mass to one physical angular direction, while the other remains as a massless Nambu--Goldstone mode.

A general string configuration is characterized by an integer winding vector $w=(w_1,w_2,w_3)^{\mathrm{T}}$.
When the axion potential becomes relevant, the number of domain walls attached to this string is given by
\begin{align}
    N_\mathrm{DW}(w)
    =
    \left|
        \sum_{i=1}^3 n_iw_i
    \right|
    \ .
\end{align}
In particular, an elementary $\Phi_i$ string has $|n_i|$ domain walls attached.
Composite strings can have no domain walls attached if their net winding of $\Theta$ vanishes.
Such configurations generally carry both winding of the remaining massless Nambu--Goldstone mode and local gauge flux, and thus have both global and local string components.

To illustrate this structure, let us consider
\begin{align}
    (q_1,q_2,q_3)
    &=
    (1,1,-3)
    \ ,
    \\
    \Theta
    &=
    2\theta_1+\theta_2+\theta_3
    \ .
\end{align}
In this example, an elementary $\Phi_1$ string has two domain walls attached, while elementary $\Phi_2$ and $\Phi_3$ strings each have one domain wall attached.
Wall-free composite configurations have winding vectors
\begin{align}
    w
    =
    \begin{pmatrix}
        w_1 \\
        w_2 \\
        -2w_1-w_2
    \end{pmatrix}
    \ .
\end{align}
While these configurations have no winding of $\Theta$, they generically  retain winding of the remaining massless mode.
When $w_1 = w_2$, the winding vector is proportional to the gauge-charge vector, corresponding to a pure local string.

Let us now consider the possible rearrangement of strings induced by the domain walls.
Since elementary $\Phi_2$ and $\Phi_3$ strings each have a single domain wall attached, they can behave as boundaries of the network, while $\Phi_1$ strings can connect different wall segments.
In particular, the two domain walls attached to a $\Phi_1$ string can connect it to two anti-strings of $\Phi_2$ and/or $\Phi_3$.
This leads to three possible wall-free composite configurations containing a single $\Phi_1$ string:
\begin{align}
    w^{(1)}
    =
    \begin{pmatrix}
        1 \\ 0 \\ -2
    \end{pmatrix}
    \ , \quad 
    w^{(2)}
    =
    \begin{pmatrix}
        1 \\ -1 \\ -1
    \end{pmatrix}
    \ , \quad 
    w^{(3)}
    =
    \begin{pmatrix}
        1 \\ -2 \\ 0
    \end{pmatrix}
    \ .
    \label{eq: minimal wall-free configurations}
\end{align}
All three configurations have vanishing winding of $\Theta$ and thus have no domain walls attached.
However, none of them is a pure local string, since their winding vectors are not proportional to the gauge-charge vector.
They therefore carry winding of the remaining massless Nambu--Goldstone mode.
The local gauge flux depends on the relative VEVs of the scalar fields, since the gauge field compensates their gradients involving the VEVs.
For certain configurations, the net gauge flux can even vanish at particular VEV ratios.

We can also consider a wall-free composite string without $\Phi_1$ winding given by
\begin{align}
    w^{\prime}
    =
    \begin{pmatrix}
        0 \\ 1 \\ -1
    \end{pmatrix}
    \ .
\end{align}
By combining $w^{(k)}$ with $k$ copies of $w^{\prime}$, we obtain
\begin{align}
    w^{(k)}+kw^{\prime}
    =
    \begin{pmatrix}
        1 \\ 1 \\ -3
    \end{pmatrix}
    \ ,
    \quad
    k=1,2,3
    \ .
\end{align}
The resulting winding vector coincides with the gauge-charge vector and thus corresponds to a pure local string.
In this configuration, the winding of the remaining massless Nambu--Goldstone mode is also canceled, leaving no long-range physical angular gradient.

This example illustrates that, in multi-field theories, domain-wall dynamics can lead to various wall-free composite strings that are not necessarily pure local strings.
These composite strings may subsequently combine into pure local strings, potentially driven by long-range interactions mediated by the remaining massless Nambu--Goldstone mode.
However, which configurations are formed and their relative abundances depend on the detailed dynamics of the string-wall network, which is beyond the scope of this work.

\bibliographystyle{apsrev4-1}
\bibliography{ref}

\end{document}